\documentclass[journal]{IEEEtran}

\usepackage{amsfonts,amsmath,amssymb,bm}
\usepackage{color}
\definecolor{brown}{rgb}{0.55,0.27,0.07}
\definecolor{orange}{rgb}{1,0.5,0}
\usepackage{graphicx}
\usepackage{cite}
\usepackage[hidelinks]{hyperref}

\def\R{\mathbb{R}}

\newcommand{\norm}[1]{\left\lVert#1\right\rVert}
\newcommand{\cV}{\mathcal V}
\newcommand{\cN}{\mathcal N}
\newcommand{\RCL}{\mathcal R^{\rm CL}}
\newcommand{\xSS}{x_{\rm ss}}
\newcommand{\vSS}{v_{\rm ss}}
\newcommand{\USS}{U_{\rm ss}}

\newtheorem{proposition}{Proposition}
\newtheorem{lemma}{Lemma}
\newtheorem{theorem}{Theorem}
\newtheorem{corollary}{Corollary}
\newtheorem{remark}{Remark}
\newtheorem{assumption}{Assumption}
\newtheorem{definition}{Definition}
\newtheorem{example}{Example}
\newenvironment{proof}{\begin{IEEEproof}}{\end{IEEEproof}}

\begin{document}

\title{Strategic Performance and Stability Filters in Receding-Horizon Games}

\author{Tatiana Tatarenko and Alberto Bemporad%
\thanks{T.~Tatarenko is with the Department of Control Theory and
Intelligent Systems, TU Darmstadt, Germany. E-mail:
{\tt\small tatiana.tatarenko@tu-darmstadt.de}.}%
\thanks{A.~Bemporad is with the IMT School for Advanced Studies,
Piazza San Francesco 19, Lucca, Italy. E-mail:
{\tt\small alberto.bemporad@imtlucca.it}.}%
\thanks{This work was funded by the Deutsche
Forschungsgemeinschaft (DFG, German Research Foundation), project
number 528033031. This work was also funded by the European Union (ERC Advanced
Research Grant COMPACT, No.~101141351). Views and opinions expressed
are however those of the authors only and do not necessarily reflect
those of the European Union or the European Research Council. Neither
the European Union nor the granting authority can be held responsible
for them. }%
}

\maketitle

\begin{abstract}
In receding-horizon games, players repeatedly compute a finite-horizon
generalized Nash equilibrium and apply its first move. Stability filters
minimally modify it to make the closed loop globally exponentially
stable. For stable linear plants, we show that the players' incentive to
deviate from the filtered loop (strategic performance) depends on where the filter is centered.
Centered at the fixed point of the unfiltered receding-horizon loop (receding-horizon steady state), 
the filter makes the incentive to deviate from the announced plan vanish and stops
intervening in finite time under a linear matrix inequality condition.
The incentive to deviate from the realized trajectory can be measured by the closed-loop
regret. The latter can grow linearly, and stays bounded if and only if the closed
loop converges to an equilibrium of the stationary game, where each
player picks a constant input and pays its stage cost at the resulting
steady state. We show how to center the filter at this equilibrium, and
how terminal prices or set-point tracking costs make the two steady states
coincide, yielding both guarantees, vanishing incentive to deviate from the announced plan and bounded closed-loop regret.
\end{abstract}


\section{Introduction}
\label{sec:intro}

Game-theoretic model predictive control (MPC) formulations, also called receding-horizon games (RHGs), extend the receding-horizon principle of MPC to multiple self-interested decision makers that act on the same dynamical system
\cite{VANDENBROEK2002937,hall2024receding,benenati2026lq}. At every
time step, each player plans a sequence of future actions that minimizes
its own cost over a finite horizon, given the 
shared dynamics and constraints, the current state, and the actuation
plans of the others, reaching a generalized Nash
equilibrium (GNE) \cite{facchinei2007generalized,fischer2014generalized}.
The players apply the first stage of the resulting GNE, and the procedure is repeated at the next time step.
Applications include demand-side management \cite{chen2014autonomous}, the charging of electric vehicles \cite{ma2011decentralized}, and robot
control \cite{spica2020realtime}. 
For convex games with shared constraints, we refer to variational GNEs
(v-GNEs), obtained by casting the GNE problem as a variational inequality,
whose solutions are characterized by equal prices for all players of the shared constraints~\cite{KULKARNI2012,FaccPang1}.

Unlike in standard MPC, the optimal cost of an RHG cannot serve as a
Lyapunov function beyond potential games, such as games in which the players share the same cost, 
and self-interested players can destabilize the plant even when it is open-loop stable
\cite{hall2026stability}. Existing approaches certify stability of a
given RHG \cite{hall2026stability}, which gives no remedy when the
certificate fails, add shared constraints on the first moves
\cite{DFB26}, or equip the finite-horizon game with stabilizing
terminal ingredients
\cite{benenati2026lq,hante2024quasi,hante2025stabilizing}. The latter
require a terminal cost compatible with all players' best responses at
once, or prior knowledge of an infinite-horizon equilibrium
\cite{benenati2026lq,Salizzoni2025}. 

Stability filters
\cite{wabersich2021predictive,wabersich2023datadriven,hsu2024safety,ames2017cbf,ames2014rapidly}
offer an alternative: they modify a nominal input as little as possible to enforce a
Lyapunov decrease, and intervene only when stability requires it. They
thus separate stability from incentives: the players' horizon costs need
not provide stability and remain available for strategic purposes.
The price is that the filtered strategy is no longer a GNE of the RHG, and that the plant dynamics
must be stable, with potential instabilities only arising from the strategic interactions. In the conference version
\cite{TB26arxiv} of this paper, we introduced such a filter for RHGs and showed that
the closed loop is globally exponentially stable, while the filtered
strategy is an $\epsilon$-GNE of the finite-horizon game with $\epsilon$
vanishing exponentially as time runs. There, we quantified the \emph{strategic
performance} of filtered strategies, i.e., of the players' incentive to
deviate from them, by the \emph{finite-horizon equilibrium gap}, which compares
the announced finite-horizon plan with unilateral deviations from that plan in the game
solved at the current state. A vanishing gap guarantees that no player
has an incentive to deviate from that plan and is a natural measure when the players are
receding-horizon optimizers. 

In this paper, we consider instead the strategic performance of the closed loop itself, measured by the \emph{closed-loop regret}, which compares a player's
\emph{realized} cost, i.e., the sum of its stage costs along the
closed-loop trajectory, with the lowest cost it could have achieved by
a different input sequence, given the opponents' realized inputs. Regret is a standard performance
measure in online learning, and it has been used to evaluate
controllers of linear systems subject to adversarial disturbances
\cite{Agarwal2019online} and predictive controllers of time-varying
systems \cite{Lin2021perturbation}, and to design receding-horizon
controllers \cite{Martin2025regret}.
Keeping the closed-loop regret small
matters in applications where the players are self-interested agents
that follow the receding-horizon law voluntarily, such as competing
firms, energy prosumers, or autonomous vehicles: a large regret gives a
player a persistent incentive to abandon the law, which would also void
the stability guarantee of the filter, whereas a bounded regret makes
the stabilized closed loop self-enforcing.

To the best of our knowledge, the closed-loop
regret of RHGs has not been studied. We show that the finite-horizon equilibrium gap and the closed-loop
regret can disagree completely, and that whether a filter makes the gap
vanish or keeps the regret bounded is determined by the steady state at
which it is centered. How to select such a steady state is therefore a central design decision for
the strategic performance of stability filters in RHGs. This parallels economic
MPC without terminal ingredients, where the optimal steady state is in
general not a fixed point of the finite-horizon economic MPC law
\cite{FaulwasserZanon2018IFAC,FaulwasserZanon2021}.

The main contributions of this paper are the following.
We propose a new \emph{regret-aware filter}, centered at the receding-horizon
steady state, i.e., the fixed point of the nominal RHG closed loop,
which makes the finite-horizon gap decay at the rate $\rho^t$, instead of the
rate $\rho^{t/2}$ ($\rho\in(0,1)$) of~\cite{TB26arxiv}; we show that, under a linear
matrix inequality condition, both filters stop intervening in finite
time (Section~\ref{sec:filter}). Next, we introduce the closed-loop regret of RHGs 
and prove that, for any closed loop that converges summably to a steady pair, it grows at a
rate equal to a stationary deviation gain; hence, it is bounded if and
only if the loop converges to an equilibrium of the stationary
game defined by the stage costs (Section~\ref{sec:closed_loop_regret}).
We also propose a \emph{reference-consistent filter}, centered at the
stationary-game equilibrium, that guarantees bounded closed-loop regret,
at the price of a finite-horizon gap that does not vanish in general
(Section~\ref{sec:stationary_reference}). In addition, we 
align the two steady states, either by terminal prices
given by the players' steady-state costates, or by set-point tracking costs
that place both at any prescribed steady state; the filters 
then achieve a vanishing gap and bounded closed-loop regret simultaneously
(Section~\ref{sec:align}). Finally, we illustrate the results numerically and discuss 
their computation (Section~\ref{sec:example}). The results can be reproduced from the Python code available at \texttt{\small \url{https://github.com/bemporad/Stability_Filters_RHG}}.

\subsection{Notation} 
For $R\succ0$, $\norm{z}_R^2=z^\top Rz$. The vector of $k$ ones is
$\mathbf 1_k$, $\otimes$ is the Kronecker product, and
$\operatorname{spr}(\cdot)$ the spectral radius. For a symmetric matrix
$M$, $\bar e(M)$ and $\underline e(M)$ denote its largest and smallest
eigenvalues. For a matrix $M$
partitioned by players, $M_i$ denotes the block (row or column, as
specified) of player $i$ and $M_{-i}$ the remaining blocks. For a
nonempty closed convex set $K$ and a map $\Phi(\cdot)$, the variational
inequality $\operatorname{VI}(K,\Phi(\cdot))$ is the problem of finding
$u^*\in K$ such that $\Phi(u^*)^\top(u-u^*)\ge0$ for all $u\in K$.

\section{Problem Setting}
\label{sec:setting}

We consider the linear system
\begin{equation}
    x(t+1)=Ax(t)+Bv(t),\qquad t=0,1,\dots
    \label{eq:system}
\end{equation}
with state $x(t)\in\R^{n_x}$ and joint input
$v(t)=(v_i(t))_{i\in\cN}\in\R^{n_v}$ of the players
$\cN=\{1,\dots,N\}$, where $v_i(t)\in\R^{n_{v,i}}$ is the input of
player $i$ and $n_v=\sum_{i\in\cN}n_{v,i}$, and $t$ denotes the discrete time index.
The shared dynamics are described by the matrices
$A\in\R^{n_x\times n_x}$ and
$B=[B_1\ \cdots\ B_N]\in\R^{n_x\times n_v}$, partitioned according to the players,
so that $Bv=\sum_{i\in\cN}B_iv_i$, where $B_i\in\R^{n_x\times n_{v,i}}$
is the input matrix of player $i$. For a player $i$, we write
$v_{-i}=(v_j)_{j\ne i}$ and $B_{-i}$ for the corresponding columns of
$B$, so that $Bv=B_iv_i+B_{-i}v_{-i}$.

We consider a receding-horizon game in which
at each time $t$, given $x=x(t)$, each player $i$ chooses a control sequence over the horizon $N_p$, 
$u_i=(u_i(0|t),\dots,u_i(N_p-1|t))$, as defined next. Let $u=(u_i)_{i\in\cN}\in\R^{n_u}$, $n_u=N_pn_v$,
denote the joint plan of all players, and $u(k|t)=(u_i(k|t))_{i\in\cN}$, $k=0,\dots,N_p-1$. 
Based on the model \eqref{eq:system}, the state predicted by the players is
\begin{equation}
    x(k|t)=A^kx+\sum_{j=0}^{k-1}A^{k-1-j}Bu(j|t),
    \qquad x(0|t)=x .
    \label{eq:prediction}
\end{equation}
We consider player $i$'s stage cost to be quadratic with linear terms,
\begin{equation}
    \ell_i(x,v)=
    \begin{bmatrix} v\\ x\end{bmatrix}^{\!\top}\!\mathcal W_i
    \begin{bmatrix} v\\ x\end{bmatrix}
    +q_i^\top v+p_i^\top x,
    \qquad \mathcal W_i\succeq0
    \label{eq:stage_cost}
\end{equation}
resulting in the player's overall cost
\begin{equation}
    J_i(u_i,u_{-i},x)=\sum_{k=0}^{N_p-1}\ell_i\bigl(x(k|t),u(k|t)\bigr).
    \label{eq:Ji}
\end{equation}
Unlike~\cite{benenati2026lq,hante2024quasi,hante2025stabilizing}, we
do not include a terminal cost, so that the horizon cost consists of
the stage costs the players actually incur, as in economic MPC without
terminal conditions. 
%

Given $x$ and $u_{-i}$, player $i$ solves
\begin{equation}
    \min_{z_i:\,(z_i,u_{-i})\in Z}J_i(z_i,u_{-i},x)
    \label{eq:game}
\end{equation}
where the set $Z$ of the imposed shared constraints over the prediction horizon 
is defined as
\begin{equation}
\begin{aligned}
    Z&=\{u:\ u(k|t)\in\cV,\ k=0,\dots,N_p-1\}\\
    \cV&=\{v:\ C_vv\le d_v\}
\end{aligned}
\label{eq:Z}
\end{equation}
with $C_v=[C_{v,1}\ \cdots\ C_{v,N}]$ partitioned by players. 
The set $Z$ is a polyhedron in the stacked input vector $u$, 
$Z=\{u:\ Cu\le d\}$, where $C$ and $d$ are constructed by stacking the stage constraints over the prediction horizon.
Note that $\cV$ is a coupling and shared constraint set. Indeed, the matrix $C_v$ rows
may couple the inputs of all players within each stage. 



By \eqref{eq:prediction} and~\eqref{eq:stage_cost}, the pseudo-gradient
$F(u,x)=(\nabla_{u_i}J_i(u,x))_{i\in\cN}$ is affine,
\begin{equation}
    F(u,x)=Hu+Gx+h
    \label{eq:affine_F}
\end{equation}
where $H=\partial F/\partial u\in\R^{n_u\times n_u}$ and
$G=\partial F/\partial x\in\R^{n_u\times n_x}$ are constant matrices,
and $h=F(0,0)\in\R^{n_u}$. The $i$-th block row of $H$ is
$\nabla^2_{u_iu}J_i$, the Hessian of player $i$'s cost with respect to
its own and all other players' plans, 
which in general is not symmetric, unless the game is a
potential game. The constant $h$ is determined by the linear terms
$q_i$ and $p_i$, and is in general nonzero.

\begin{assumption}
\label{ass:main}
$\cV$ is a nonempty compact polyhedron, and $A$ is Schur stable.
\end{assumption}

\begin{assumption}
\label{ass:monotone}
The game is strongly monotone, i.e., $w^\top Hw\ge\mu_F\norm{w}^2$ for
all $w\in\R^{n_u}$, with $\mu_F>0$.
\end{assumption}

Assumption~\ref{ass:main} is a standing assumption. Since $H$ does not
depend on $x$, Assumption~\ref{ass:monotone} means that $F(\cdot,x)$ is
$\mu_F$-strongly monotone, uniformly in $x$. By evaluating $w^\top Hw$ at any $w$ 
whose nonzero entries correspond to the block of player $i$, Assumption~\ref{ass:monotone} implies
that the $i$-th diagonal block $H_{ii}$ of $H$ satisfies $H_{ii}\succeq m_iI$ with $m_i=\underline e(H_{ii})\ge\mu_F$, i.e., that each
$J_i(\cdot,u_{-i},x)$ is $m_i$-strongly convex in $u_i$.

Under Assumptions~\ref{ass:main} and~\ref{ass:monotone}, the
game~\eqref{eq:game} has a particular GNE, the \emph{variational GNE}
(v-GNE) $S(x)$, defined as the unique solution of the variational inequality
$\operatorname{VI}(Z,F(\cdot,x))$ associated with the GNE problem, i.e., the unique $S(x)\in Z$ such
that $F(S(x),x)^\top(u-S(x))\geq 0$ for all $u\in Z$,
where $Z$ is a nonempty compact polyhedron. Moreover, $S$ is
globally Lipschitz, i.e.,
\begin{equation}
    \norm{S(x)-S(y)}\le L_S\norm{x-y},\qquad L_S\le\norm{G}/\mu_F,
    \label{eq:S_lip}
\end{equation}
see \cite[Thm.~2.3.3]{FaccPang1}. By letting $\Xi$ such that
$u(0|t)=\Xi u$, the nominal RHG closed loop is 
\begin{equation}
    x(t+1)=Ax(t)+B\Xi S(x(t)).
\label{eq:nominal-cl}
\end{equation}

Even when $A$ is Schur stable, the nominal
closed loop~\eqref{eq:nominal-cl} may be unstable, because the players' self-interested
decisions can destabilize each other \cite{hall2026stability}. Our goal
is to modify the players' moves $v(t)=\Xi S(x(t))$ so that ($i$) the closed loop is stable
and converges asymptotically to a steady state, which has to be chosen, and ($ii$) the modified play 
remains strategically acceptable, in that each player pursues its own cost, and no
player has an incentive to deviate unilaterally, at least
asymptotically. The modification should be minimal, i.e., it should
change $\Xi S(x(t))$ only when this is needed for
stability. In the next sections, we design such modifications using
stability filters and measure the incentive to deviate in two ways: by
the finite-horizon equilibrium gap, i.e., the players' incentive
to deviate from the announced {\it predicted} plan resulting from the game solved at the current
state (Section~\ref{sec:filter}), and by the closed-loop regret,
i.e., their incentive to deviate from the {\it actual} realized trajectory, given the
other players' realized inputs (Section~\ref{sec:closed_loop_regret}).


\section{Stability Filters and the Finite-Horizon Equilibrium Gap}
\label{sec:filter}

Let us call \emph{steady state} a pair $(x_s,u_s)$ such that
\[
    x_s=Ax_s+B\Xi u_s,\qquad u_s\in Z
\]
i.e., applying the first stage of a feasible sequence $u_s$
keeps the system at $x_s$.
A \emph{stability filter} enforces the decrease of a Lyapunov function centered
at a steady state. Under the assumption that $A$ is Schur stable, let $P\succ0$ solve $A^\top PA-P=-Q$ for some
$Q\succ0$, $V(\xi)=\xi^\top P\xi$,
$\rho_A=\bar e(P^{-1/2}A^\top PAP^{-1/2})<1$, and fix
$\rho\in[\rho_A,1)$. Given a steady state $(x_s,u_s)$ and $R\succ0$, the
\emph{stability filter} centered at $(x_s,u_s)$ replaces, at each state
$x$, the v-GNE $S(x)$ by the closest joint plan in $Z$ that enforces a
decrease of $V(x-x_s)$ along the closed loop:
\begin{equation}
\begin{aligned}
    \min_{u\in Z}\quad&\tfrac12\norm{u-S(x)}_R^2\\
    \text{s.t.}\quad&V(Ax+B\Xi u-x_s)\le\rho V(x-x_s).
\end{aligned}
\label{eq:filter_generic}
\end{equation}
As $S(x)\in Z$, the filter intervenes, i.e., its solution differs from $S(x)$, only if
$S(x)$ violates the decrease condition. The choice of the
steady state in~\eqref{eq:filter_generic} leaves considerable freedom to the designer to
express what the closed loop
should achieve. In this section we choose the steady state that is
generated by the players' own receding-horizon decisions, according
with the following definition.

\begin{definition}
\label{def:rh_ss}
A pair $(\bar x,\bar u)$ is a \emph{receding-horizon steady state} if
\begin{equation}
    \bar u=S(\bar x),\qquad \bar x=A\bar x+B\Xi\bar u.
    \label{eq:fixed_point}
\end{equation}
\end{definition}

At $\bar x$, the players' receding-horizon decisions keep the state at
$\bar x$, and the announced plan is an equilibrium of the game they
solve. This choice is also the only one compatible with a minimally
invasive filter: if a filter centered at $x_s$ does not intervene at
$x_s$, then $S(x_s)$ satisfies $V(Ax_s+B\Xi S(x_s)-x_s)\le\rho V(0)=0$,
i.e., $x_s=Ax_s+B\Xi S(x_s)$, so $x_s$ is the state of a
receding-horizon steady state. 

\begin{proposition}
\label{prop:fixed_point}
Under Assumption~\ref{ass:main}, a receding-horizon steady state exists.
Moreover, with $M=(I-A)^{-1}B\Xi$, the pair $(\bar x,\bar u)$ satisfies
\eqref{eq:fixed_point} if and only if $\bar x=M\bar u$ and $\bar u$
solves the affine variational inequality $\operatorname{VI}(Z,(H+GM)u+h)$.
It is unique if, in addition, either Assumption~\ref{ass:monotone} holds and
$L_S\norm{M}<1$, or $H+GM$ is strictly monotone, i.e.,
$w^\top(H+GM)w>0$ for all $w\neq0$.
\end{proposition}

The proof is given in Appendix~\ref{app:pf:prop:fixed_point}.



If several receding-horizon steady states exist, one is fixed offline,
and all results below hold relative to this choice.

\subsection{Stability filter centered at the receding-horizon steady state}
\label{sec:arxiv_results}
We recall the filter of \cite{TB26arxiv} and the corresponding results.
The proposed (projection) stability filter is \eqref{eq:filter_generic} centered
at the receding-horizon steady state, $(x_s,u_s)=(\bar x,\bar u)$ as in~\eqref{eq:fixed_point}
\begin{equation}
\begin{aligned}
    \widetilde S(x)=\arg\min_{u\in Z}\quad&\tfrac12\norm{u-S(x)}_R^2\\
    \text{s.t.}\quad&V(Ax+B\Xi u-\bar x)\le\rho V(x-\bar x)
\end{aligned}
\label{eq:filter}
\end{equation}
and the filtered closed loop is
\begin{equation}
    x(t+1)=Ax(t)+B\Xi\widetilde S(x(t)).
    \label{eq:filtered_loop}
\end{equation}
\begin{definition}
\label{def:gap}
For $x\in\R^{n_x}$ and $u\in Z$, the \emph{finite-horizon equilibrium gap}
is
\begin{equation}
    \epsilon(u,x)=\max_{i\in\cN}\Bigl\{J_i(u,x)-
    \min_{z_i:(z_i,u_{-i})\in Z}J_i(z_i,u_{-i},x)\Bigr\}
    \label{eq:gap}
\end{equation}
\end{definition}

The gap $\epsilon(u,x)$ is the largest reduction of the horizon cost
$J_i$ that a player $i$ can obtain by unilaterally changing its plan
$u_i$, given the plans $u_{-i}$ of the other players. Thus $\epsilon(u,x)=0$ if and only if $u$ is a GNE of the
finite-horizon game at $x$, and $\epsilon(u,x)\le\epsilon$ means that
$u$ is an $\epsilon$-GNE. In \cite{TB26arxiv}, $\epsilon$ was called
the maximum unilateral regret; we call it the gap to distinguish it from
the closed-loop regret of Section~\ref{sec:closed_loop_regret}. 

Let $\lambda(x)\ge0$ be KKT multipliers of the v-GNE, i.e.,
\begin{equation*}
    F(S(x),x)+C^\top\lambda(x)=0,\qquad \lambda(x)^\top(d-CS(x))=0 .
\end{equation*}
If the active rows of $C$ are linearly dependent, the multipliers are
not unique; we fix a selection $x\mapsto\lambda(x)$ that is bounded on
bounded sets of states, which exists \cite{TB26arxiv}. The following theorem collects the properties of the filter~\eqref{eq:filter} established in~\cite{TB26arxiv}.

\begin{theorem}
\label{thm:gap}
Let Assumptions~\ref{ass:main} and~\ref{ass:monotone} hold and $\rho\in[\rho_A,1)$. Then:
\begin{enumerate}
\item[$i$)] \emph{Well-posedness:} \eqref{eq:filter} has a unique
solution for every $x$.
\item[$ii$)] \emph{Nonintervention:} if
\begin{equation}
    V(Ax+B\Xi S(x)-\bar x)\le\rho V(x-\bar x)
    \label{eq:nominal_contraction}
\end{equation}
then $\widetilde S(x)=S(x)$ and $\epsilon(\widetilde S(x),x)=0$.
\item[$iii$)] \emph{Stability:} along \eqref{eq:filtered_loop},
$\norm{x(t)-\bar x}\le\sqrt{\kappa_P}\,\rho^{t/2}\norm{x_0-\bar x}$,
where $\kappa_P=\bar e(P)/\underline e(P)$.
\item[$iv$)] \emph{Gap rate:} for every $x$ and $u\in Z$, with
$\delta=u-S(x)$,
\begin{equation}
    \epsilon(u,x)\le\lambda(x)^\top(d-Cu)+\max_i\frac{\norm{(H\delta)_i}^2}{2m_i}.
    \label{eq:gap_bound}
\end{equation}
Moreover, along \eqref{eq:filtered_loop}, for every $x_0$, there is a finite
$C_\epsilon(x_0)$ with $\epsilon(t)\le C_\epsilon(x_0)\norm{x(t)-\bar x}$
for all $t\ge0$, i.e., $\epsilon(t)=O(\rho^{t/2})$, where $C_\epsilon(x_0)$
depends on $x_0$ through $\norm{x_0-\bar x}$ and the bound of $\lambda(x)$ on the sublevel set
$\{x:\ V(x-\bar x)\le V(x_0-\bar x)\}$.
\end{enumerate}
\end{theorem}

The first term in \eqref{eq:gap_bound} is the first-order loss caused by
releasing active, positively priced constraints, and the second is the
second-order loss caused by perturbing stationarity. 
The projection filter controls only $\norm{\delta}$, so the first term is in general of first order in $\norm{x-\bar x}$, which explains the rate $\rho^{t/2}$.

\subsection{Regret-aware stability filter}
\label{sec:regret_aware}
As mentioned, the projection filter~\eqref{eq:filter} does not account for the loss
$\lambda(x)^\top(d-Cu)$ in \eqref{eq:gap_bound} caused by the slackness of active constraints. Here we propose a regret-aware
stability filter, which takes this loss into account. Let $D_H=\operatorname{blkdiag}(H_{ii})$, where
$H_{ii}\succeq m_iI$ is the Hessian of $J_i$ in $u_i$, and
$R_H=H^\top D_H^{-1}H$.

\begin{lemma}
\label{lem:certificate}
Under Assumptions~\ref{ass:main} and~\ref{ass:monotone}, $R_H\succ0$, and for every $R\succeq R_H$,
every $x$, and every $u\in Z$,
\begin{equation}
    0\le\epsilon(u,x)\le\Psi_x(u):=\tfrac12\norm{u-S(x)}_R^2+\lambda(x)^\top(d-Cu)
    \label{eq:Psi}
\end{equation}
with $\Psi_x(S(x))=0$.
\end{lemma}

The proof, given in Appendix~\ref{app:pf:lem:certificate}, expands each
player's cost exactly to second order and bounds the first-order term by
the KKT conditions of the v-GNE.

The result above motivates the \emph{regret-aware stability filter} which minimizes the certificate:
\begin{equation}
\begin{aligned}
    \widetilde S^{\rm ra}(x)=\arg\min_{u\in Z}\quad&\Psi_x(u)\\
    \text{s.t.}\quad&V(Ax+B\Xi u-\bar x)\le\rho V(x-\bar x)
\end{aligned}
\label{eq:ra_filter}
\end{equation}
Compared with \eqref{eq:filter}, only the
linear term $-\lambda(x)^\top Cu$ is added to the objective, so
\eqref{eq:ra_filter} is still a strongly convex second-order cone
program, and $(S(x),\lambda(x))$ are returned by any primal-dual v-GNE
solver (see also Section~\ref{sec:example} for more details regarding the calculation of $(S(x),\lambda(x))$).

\begin{theorem}
\label{thm:ra}
Let Assumptions~\ref{ass:main} and~\ref{ass:monotone} hold, $\rho\in[\rho_A,1)$, and $R\succeq R_H$. Then:
\begin{enumerate}
\item[$i$)] \emph{Well-posedness:} \eqref{eq:ra_filter} has a unique
solution for every $x$.
\item[$ii$)] \emph{Nonintervention:} if \eqref{eq:nominal_contraction}
holds, then $\widetilde S^{\rm ra}(x)=S(x)$ and
$\epsilon(\widetilde S^{\rm ra}(x),x)=0$.
\item[$iii$)] \emph{Stability:} the closed loop
$x(t+1)=Ax(t)+B\Xi\widetilde S^{\rm ra}(x(t))$ satisfies
the bound of Theorem~\ref{thm:gap}($iii$).
\item[$iv$)] \emph{Gap rate:} along the closed loop, for every $x_0$,
there is a finite $C(x_0)$ with $\epsilon(t)\le C(x_0)\rho^t$ for all
$t\ge0$, i.e., $\epsilon(t)=O(\rho^t)$.
\end{enumerate}
\end{theorem}
The proof is given in Appendix~\ref{app:pf:thm:ra}.
Note that both the projection filter \eqref{eq:filter} and the regret-aware filter
\eqref{eq:ra_filter} drive not only the state but also the applied input
to the receding-horizon steady state, summably in time. 

\begin{lemma}
\label{lem:summable}
Let Assumptions~\ref{ass:main} and~\ref{ass:monotone} hold, let $\rho\in[\rho_A,1)$ and
$R\succeq R_H$, and let $\bar v=\Xi\bar u$. Then, for every $x_0$, the
closed loops $x(t+1)=Ax(t)+Bv(t)$ of both filters \eqref{eq:filter}
and \eqref{eq:ra_filter}, with the applied input $v(t)=\Xi\widetilde S(x(t))$
and $v(t)=\Xi\widetilde S^{\rm ra}(x(t))$, respectively, satisfy
\[
    \sum_{t\ge0}\bigl(\norm{x(t)-\bar x}+\norm{v(t)-\bar v}\bigr)<\infty .
\]
\end{lemma}

The proof, given in Appendix~\ref{app:pf:lem:summable}, combines the
geometric contraction of the state with a bound on the distance between
the filtered plan and $\bar u$. We will use this result in Section~\ref{sec:closed_loop_regret} for the closed-loop regret analysis.

\subsection{Nonintervention after finite time}
\label{sec:finite_time}
Both filters~\eqref{eq:filter} and~\eqref{eq:ra_filter} do not intervene whenever $S(x)$ satisfies
\eqref{eq:nominal_contraction}. We now give a simple condition under
which this holds after a finite time. Let $\xi=x-\bar x$, let
$\mathcal A$ be the active set of $C\bar u\le d$, with rows
$C_{\mathcal A}$, and let the columns of $\Theta$ form an orthonormal basis
of $\ker C_{\mathcal A}$. If the rows of $C_{\mathcal A}$ are linearly
independent and strict complementarity holds at $\bar u$, the
equilibrium plan is affine near $\bar x$, $S(\bar x+\xi)=\bar u+K\xi$,
with the \emph{local gain}
\begin{equation}
    K=-\Theta(\Theta^\top H\Theta)^{-1}\Theta^\top G
    \label{eq:K}
\end{equation}
so that the nominal RHG closed loop near $\bar x$ is
$x^+-\bar x=(A+B\Xi K)\xi$. This is the classical sensitivity result for
parametric programs and variational inequalities under linear
independence and strict complementarity
\cite[Ch.~5]{FaccPang1}. In multiparametric
quadratic programming, it is the affine gain on a critical region \cite{BMDP02}. 

\begin{theorem}
\label{thm:finite_time}
Let Assumptions~\ref{ass:main} and~\ref{ass:monotone} hold, let
$R\succeq R_H$ for the regret-aware filter, let the rows of
$C_{\mathcal A}$ be linearly independent with strict complementarity at
$\bar u$, and let
\begin{equation}
    (A+B\Xi K)^\top P(A+B\Xi K)\preceq\rho P .
    \label{eq:local_contraction}
\end{equation}
Then there is $\eta>0$ such that, for both filters
$S^{\rm f}\in\{\widetilde S,\widetilde S^{\rm ra}\}$, $S^{\rm f}(x)=S(x)$
on the forward invariant set $\Omega_\eta=\{x:\ V(x-\bar x)\le\eta\}$,
and, for every $x_0$, $S^{\rm f}(x(t))=S(x(t))$ and $\epsilon(t)=0$ for
all $t\ge T(x_0)$, where $T(x_0)=0$ if $V(x_0-\bar x)\le\eta$ and
$T(x_0)=\lceil\log(\eta/V(x_0-\bar x))/\log\rho\rceil$ otherwise.
\end{theorem}

The proof is given in Appendix~\ref{app:pf:thm:finite_time}. Linear
independence and strict complementarity hold for generic data. If
strict complementarity fails, $S$ is still piecewise affine near
$\bar x$, $S(\bar x+\xi)=\bar u+K_j\xi$ on finitely many polyhedral
cones \cite{BMDP02}, and the conclusion of
Theorem~\ref{thm:finite_time} holds if \eqref{eq:local_contraction}
holds for every gain $K_j$. Two cases are of particular interest. If the active constraints determine $\bar u$
as a nondegenerate vertex of $Z$, i.e., $\ker C_{\mathcal A}=\{0\}$,
then $K=0$, and \eqref{eq:local_contraction} reduces to
$A^\top PA\preceq\rho P$, which holds for every admissible $P$ and
$\rho\in[\rho_A,1)$. If, instead, no constraint is active, then
$K=-H^{-1}G$, and \eqref{eq:local_contraction} requires the
unconstrained nominal RHG to contract in $V$ near $\bar x$, which fails
if the players destabilize each other \cite{hall2026stability}. Active
constraints thus remove directions in which the equilibrium plan reacts
to the state and make nonintervention easier. If
\eqref{eq:local_contraction} fails, e.g., if
$\operatorname{spr}(A+B\Xi K)\ge1$, the filters intervene at states
arbitrarily close to $\bar x$. In this case, the faster gap decay of the
regret-aware filter (Theorem~\ref{thm:ra}) matters beyond the transient.
Since \eqref{eq:local_contraction} and $A^\top PA\preceq\rho P$ are
linear in $P$, a suitable $P$ can be found by semidefinite programming.
The local contraction condition \eqref{eq:local_contraction} is weaker
than the certificate of \cite[Thm.~1]{hall2026stability} for global
stability of the nominal RHG; see Appendix~\ref{app:hall} for more details.

\section{Stability Filters and Closed-Loop Regret}
\label{sec:closed_loop_regret}

In the previous section, we focused on the finite-horizon equilibrium gap (see Definition~\ref{def:gap}), which
compares the {\it predicted} plan $u$ with unilateral deviations in the
finite-horizon game solved at the current state $x$. Here, we  consider instead the \emph{realized
closed-loop cost} that player $i$ could have achieved along an
{\it actual} closed-loop trajectory of length $T$, i.e., 
\[
    J^{\rm CL}_{i,T}=\sum_{t=0}^{T-1}\ell_i\bigl(x(t),v(t)\bigr),
\]
where $v(t)=\Xi u(t)$ are the implemented inputs corresponding to the closed-loop states $x(t)$, $x(0)=x_0$, for $t=0,\ldots,T-1$.

\begin{definition}
\label{def:RCL}
The \emph{closed-loop regret} of player $i$ over the horizon $T$
is
\begin{equation}
    \RCL_{i,T}=J^{\rm CL}_{i,T}-\inf_{w_i\in\mathcal D_{i,T}}
    \sum_{t=0}^{T-1}\ell_i\bigl(z(t),(w_i(t),v_{-i}(t))\bigr),
    \label{eq:RCL}
\end{equation}
where 
\[\begin{aligned}
\mathcal D_{i,T}&=\bigl\{(w_i(t))_{t<T}:\ (w_i(t),v_{-i}(t))\in\cV, \forall t<T\bigr\},\\
z(0)&=x_0, \quad z(t+1)=Az(t)+B_iw_i(t)+B_{-i}v_{-i}(t).
\end{aligned}
\]
\end{definition}
Note that in~\eqref{eq:RCL}, the opponents' inputs are fixed at their
realized values and do not react to player~$i$'s deviation. Thus,
$\RCL_{i,T}$ is an external (hindsight) regret, as in online learning and control \cite{Barakat2025online}. It measures what player~$i$ could have saved by abandoning the
receding-horizon law, given the play of the others. Bounded regret is
therefore a property of the realized play, not an equilibrium property. Hence, it generally does not make the receding-horizon law a Nash equilibrium of an
infinite-horizon dynamic game.
Since the realized sequence $v(0),\ldots,v(T-1)$ is admissible, $\RCL_{i,T}\ge0$. 
The closed-loop regret captures the purely strategic viewpoint of each player, who
in hindsight only cares about its own cumulative cost, with no direct consideration about the stability of the closed loop or the steady state it converges to. 

If $\RCL_{i,T}\leq K_i$ for all $T$, the best unilateral deviation in
hindsight saves player $i$ at most $K_i$ in total, i.e., at most
$K_i/T\to0$ per step, so no player has a lasting incentive to deviate
from the realized play. If instead $\RCL_{i,T}$ is unbounded, player $i$ could have saved an
arbitrarily large amount by deviating. In this case, player $i$ has a persistent incentive to abandon the
strategy that generates its inputs $v_i(t)$. 

It is therefore desirable to design a filter for RHGs that ensures the resulting closed loop has \emph{bounded regret} for every player. In fact, the vanishing of the finite-horizon gap $\epsilon(\widetilde S(x(t)),x(t))$ along the filtered closed loop (Theorems~\ref{thm:gap} and~\ref{thm:ra}) does not imply that the
closed-loop regret $\RCL_{i,T}$ in \eqref{eq:RCL} is bounded, even when
the filter never intervenes, as the following simple example shows.

\begin{example}
\label{ex:linear_regret} 
Consider two players acting on a unit delay of the sum of their inputs,
$x(t+1)=v_1(t)+v_2(t)$, with $\cV=[-2,2]^2$,
$N_p=1$, and
\[
    \ell_1(x,v)=x^2-2x+(v_1+v_2)^2,\qquad \ell_2(x,v)=x^2-2x+v_2^2
\]
i.e., player~1 pays for the total input and player~2 only for its own.
Since $J_i(u,x)=\ell_i(x,u)$, $H=\left[\begin{smallmatrix}2&2\\0&2\end{smallmatrix}\right]$
is not symmetric, so the game is not a potential game, and
Assumptions~\ref{ass:main} and~\ref{ass:monotone} hold with $\mu_F=1$.
The v-GNE is $S(x)=0$ for all $x$, so $(\bar x,\bar v)=(0,0)$, the
filter~\eqref{eq:filter} never intervenes, and, from $x_0=0$,
$\epsilon(t)=0$ and $J^{\rm CL}_{i,T}=0$. For player $i$, the sequence
$w_i(t)=\tfrac12$, $t=0,\dots,T-1$, with the other player's input at its
realized value $0$, is admissible for~\eqref{eq:RCL}, although it need not
satisfy the Lyapunov decrease, and gives $z(t)=\tfrac12$ for $t\geq1$.
Its cost in~\eqref{eq:RCL} is
$\sum_{t=0}^{T-1}\ell_i\bigl(z(t),(w_i(t),0)\bigr)=\tfrac14+(T-1)(\tfrac14-1+\tfrac14)=\tfrac14-\tfrac12(T-1)$. Hence $\RCL_{i,T}\geq\tfrac T2-\tfrac34$
grows linearly in $T$ for both players.
\hfill$\blacksquare$
\end{example}

The receding-horizon steady state is determined by the players'
horizon costs. The closed-loop regret, instead, depends on the players'
stage costs at steady state. This leads to a second notion of steady
state, based on the stationary game, which we introduce next.

\subsection{Stationary game and growth rate of the closed-loop regret}
\label{sec:stat_game}
The results of this subsection apply to an arbitrary closed loop, not
necessarily generated by the receding-horizon game or a filter. Unlike
Section~\ref{sec:filter}, they do not rely on the linear-quadratic
structure of the game, nor on Assumption~\ref{ass:monotone}: besides
Assumption~\ref{ass:main}, they only use that each $\ell_i$ is
continuously differentiable and convex in $(x,v_i)$ for every fixed
$v_{-i}$, which holds for~\eqref{eq:stage_cost} since
$\mathcal W_i\succeq0$.

Since $A$ is Schur (Assumption~\ref{ass:main}), every constant joint
input $v$ generates the steady state $Dv$, $D=(I-A)^{-1}B$. We call
$(x_s,v_s)$ a \emph{steady pair} if $x_s=Dv_s$ and $v_s\in\cV$. Unlike a
steady state $(x_s,u_s)$ of Section~\ref{sec:filter}, which contains a
whole plan, a steady pair contains only the stage input; if $(x_s,u_s)$
is a steady state, then $(x_s,\Xi u_s)$ is a steady pair. The
one stage \emph{stationary cost} for each player $i$ is
\begin{equation}
    \phi_i(v_i;v_{-i})=\ell_i\bigl(D(v_i,v_{-i}),(v_i,v_{-i})\bigr).
    \label{eq:phi}
\end{equation}
Each $\phi_i$ is convex in $v_i$, as the composition of $\ell_i$, convex
in $(x,v_i)$, with the affine map $v_i\mapsto(D(v_i,v_{-i}),v_i)$.
Note that $\ell_i(x_s,v_s)=\phi_i(v_{s,i};v_{s,-i})$ for every steady
pair.

We say that a closed loop \emph{converges summably to a steady pair $(x_s,v_s)$}, if
$\sum_{t\ge0}(\norm{x(t)-x_s}+\norm{v(t)-v_s})<\infty$. With
the opponents at $v_{s,-i}$, the lowest stationary cost that player $i$
can achieve is the value of its stationary best-response problem,
$\min_{w_i}\{\phi_i(w_i;v_{s,-i}):\ (w_i,v_{s,-i})\in\cV\}$. In terms of
the partition $C_v=[C_{v,i}\ C_{v,-i}]$ (see~\eqref{eq:Z}), the
constraint reads $C_{v,i}w_i\le b_{i,s}$ with
$b_{i,s}=d_v-C_{v,-i}v_{s,-i}$. According to this definition, define the 
best-response value function for player $i$
\begin{equation}
    \phi^\star_i(b)=\min_{w_i}\bigl\{\phi_i(w_i;v_{s,-i}):\ C_{v,i}w_i\le b\bigr\}
    \label{eq:pvalue}
\end{equation}
mapping the right-hand side $b$ of the constraint to the minimal achievable stationary cost for player $i$,
and the corresponding \emph{stationary deviation gain} of player $i$
\begin{equation}\label{eq:sdg}
    \delta_i^\star=\ell_i(x_s,v_s)-\phi^\star_i(b_{i,s}),
\end{equation}
which is the reduction of the stage cost at steady pair that player $i$
obtains by unilaterally switching its constant input from $v_{s,i}$ to a
minimizer of~\eqref{eq:pvalue} at $b_{i,s}$, with the opponents at
$v_{s,-i}$. Since $v_{s,i}$ is feasible for \eqref{eq:pvalue} at
$b_{i,s}$, we have $\delta_i^\star\ge0$, with $\delta_i^\star=0$ if and
only if $v_{s,i}$ is a \emph{stationary best response}, i.e., a
minimizer of \eqref{eq:pvalue} at $b_{i,s}$. The next theorem shows that
$\delta_i^\star$ is exactly the growth rate of the closed-loop regret of
player $i$.

\begin{theorem}
\label{thm:rate}
Let Assumption~\ref{ass:main} hold, and let a closed loop converge
summably to a steady pair $(x_s,v_s)$. Then, for every player $i$, there
are constants $K_i,K_i'\ge0$, independent of $T$, such that
\begin{equation*}
    T\delta_i^\star-K_i'\ \le\ \RCL_{i,T}\ \le\ T\delta_i^\star+K_i
    \qquad\forall T\geq 0.
\end{equation*}
In particular, $\lim_{T\to\infty}\RCL_{i,T}/T=\delta_i^\star$.
\end{theorem}

 The proof is given in Appendix~\ref{app:pf:thm:rate}. 

In Example~\ref{ex:linear_regret}, the closed loop stays at the
receding-horizon steady state $(\bar x,\bar v)=(0,0)$, so
Theorem~\ref{thm:rate} applies with the steady pair
$(x_s,v_s)=(0,0)$, at which $\ell_i(0,0)=0$. If player~$i$ holds the
constant input $w$ and the other player keeps its input at $0$, the
state settles at $w$, so $\phi_i(w;0)=\ell_i\bigl(w,(w,0)\bigr)=2w^2-2w$
for player~1, and likewise for player~2. This is minimized over $[-2,2]$
by $w=\tfrac12$, with value $-\tfrac12$. Hence
$\delta_i^\star=0-(-\tfrac12)=\tfrac12$, which is exactly the slope of
the closed-loop regret found in Example~\ref{ex:linear_regret}.

Theorem~\ref{thm:rate} suggests the following notion of equilibrium
of the \emph{stationary game}, in which each player $i$
minimizes $\phi_i(v_i;v_{-i})$ over $v_i$, subject to the shared
constraint $v\in\cV$.

\begin{definition}\label{def:statG}
A steady pair $(\xSS,\vSS)$ is a
\emph{stationary-game GNE} if, for all $i\in\cN$, $v_{{\rm ss},i}$ is a
stationary best response, i.e.,
$v_{{\rm ss},i}\in\arg\min\{\phi_i(w_i;v_{{\rm ss},-i}):\ (w_i,v_{{\rm ss},-i})\in\cV\}$.
\end{definition}

\begin{lemma}
\label{lem:stationary_exists}
Under Assumption~\ref{ass:main}, a stationary-game GNE exists.
\end{lemma}
\begin{proof}
The pseudo-gradient of the stationary game is continuous and $\cV$ is
compact and convex, so its VI has a solution
\cite[Cor.~2.2.5]{FaccPang1}, which is a GNE, since each $\phi_i$ is
convex in $v_i$.
\end{proof}

\begin{corollary}
\label{cor:dichotomy}
Let Assumption~\ref{ass:main} hold, and let a closed loop converge
summably to a steady pair $(x_s,v_s)$. Then
$\sup_{T\ge1}\RCL_{i,T}<\infty$ for every player $i$ if and only if
$(x_s,v_s)$ is a stationary-game GNE. Otherwise, $\RCL_{i,T}$ grows
linearly at rate $\delta_i^\star>0$ for every player $i$ for which
$v_{s,i}$ is not a stationary best response.
\end{corollary}
\begin{proof}
By Theorem~\ref{thm:rate}, $\RCL_{i,T}$ is bounded if and only if
$\delta_i^\star=0$, i.e., if and only if $v_{s,i}$ is a stationary best
response. This holds for all $i$ if and only if $(x_s,v_s)$ is a
stationary-game GNE.
\end{proof}

\begin{remark}
\label{rem:constant_input}
Let $(\xSS,\vSS)$ be a stationary-game GNE, and apply the constant input
$v(t)\equiv \vSS$. Since $A$ is Schur,
$x(t)-\xSS=A^t(x_0-\xSS)$ converges summably. By
Corollary~\ref{cor:dichotomy}, the closed-loop regret is then bounded.
Bounded regret is thus a property of the steady state only: it does not
distinguish this constant open-loop strategy from a receding-horizon
feedback law. The two differ in the transient, i.e., in the constants
$K_i,K_i'$ of Theorem~\ref{thm:rate}, which the constant input does not
try to reduce, as it ignores the state. In the example of
Section~\ref{sec:drones}, the filters with terminal prices yield lower
regret than the constant input for every player
(Fig.~\ref{fig:drone_regret}); a general comparison of these constants
is left for future work.
\hfill$\blacksquare$
\end{remark}

We now apply Corollary~\ref{cor:dichotomy} to the filters of
Section~\ref{sec:filter}.

\begin{corollary}
\label{cor:first_coordinate}
Let Assumptions~\ref{ass:main} and~\ref{ass:monotone} hold, let $(\bar x,\bar u)$ be the
receding-horizon steady state from Definition~\ref{def:rh_ss}. Let $\bar v=\Xi\bar u$. Then, for every
initial state $x_0$, the closed loops of both filters \eqref{eq:filter}
and \eqref{eq:ra_filter} satisfy $\sup_T\RCL_{i,T}<\infty$ for all $i$
if and only if $(\bar x,\bar v)$ is a stationary-game GNE. Otherwise,
$\RCL_{i,T}/T\to\delta_i^\star>0$ for every player $i$ for which
$\bar v_i$ is not a stationary best response.
\end{corollary}
\begin{proof}
By \eqref{eq:fixed_point}, $\bar x=A\bar x+B\bar v$, i.e.,
$\bar x=D\bar v$, and $\bar v\in\cV$, because $\bar u\in Z$ and $Z$ is
stagewise \eqref{eq:Z}. Hence $(\bar x,\bar v)$ is a steady pair. By Lemma~\ref{lem:summable}, both closed loops
converge summably to $(\bar x,\bar v)$, and the claim follows from
Corollary~\ref{cor:dichotomy} with $(x_s,v_s)=(\bar x,\bar v)$.
\end{proof}

The statement above holds for every initial state, including $x_0=\bar x$.
There, the filters never intervene, the closed loop stays at
$(\bar x,\bar v)$, and the finite-horizon gap is zero at all times. Yet,
unless $(\bar x,\bar v)$ is a stationary-game GNE, the closed-loop
regret grows linearly, as in Example~\ref{ex:linear_regret}.

\begin{remark}
\label{rem:two_notions}
Theorems~\ref{thm:gap} and~\ref{thm:ra} and
Corollary~\ref{cor:dichotomy} show that the two notions of strategic performance, i.e., the finite-horizon gap and the closed-loop regret, select
two different steady states. The finite-horizon gap vanishes along the
closed loops of both the projection filter \eqref{eq:filter} and the
regret-aware filter \eqref{eq:ra_filter} because these loops converge to
the receding-horizon steady state \eqref{eq:fixed_point}, where the announced plan is the
v-GNE. The closed-loop regret is bounded if and only if the loop
converges to a stationary-game GNE. The two coincide only in special
cases. Section~\ref{sec:align} shows how to make them coincide by
modifying the players' horizon costs, either by terminal prices or by
set-point tracking costs.
\hfill$\blacksquare$
\end{remark}

\subsection{Filters targeting the stationary-game GNE}
\label{sec:stationary_reference}

Corollary~\ref{cor:dichotomy} suggests to let the filter target a
stationary-game GNE $(\xSS,\vSS)$ directly; such a GNE exists by
Lemma~\ref{lem:stationary_exists}. Let $\USS$ be the constant
plan with $\USS(k|t)=\vSS$ for all $k$; $\USS\in Z$ by \eqref{eq:Z}, and $\Xi \USS=\vSS$. In general,
$\USS\ne S(\xSS)$.

Let $\alpha:\R^{n_x}\to[0,1]$ satisfy $\alpha(\xSS)=0$ and the growth
bound
\begin{equation}
    \alpha(x)\le L_\alpha\norm{x-\xSS}\qquad\text{for all }x
    \label{eq:alpha_growth}
\end{equation}
for some $L_\alpha>0$, e.g., $\alpha(x)=\min\{1,\norm{x-\xSS}/\kappa\}$
with $\kappa>0$, for which $L_\alpha=1/\kappa$. By defining the input reference
\[
    U_{\rm ref}(x)=\USS+\alpha(x)(S(x)-\USS)
\]
we introduce the
\emph{reference-consistent filter}
\begin{equation}
\begin{aligned}
    \widehat S(x)=\arg\min_{u\in Z}\quad&\tfrac12\norm{u-U_{\rm ref}(x)}_R^2\\
    \text{s.t.}\quad&V(Ax+B\Xi u-\xSS)\le\rho V(x-\xSS)
\end{aligned}
\label{eq:refc_filter}
\end{equation}
which aims at following the v-GNE $S(x)$ far from
$\xSS$ and the stationary plan $\USS$ near $\xSS$.

\begin{remark}
\label{rem:why_ref}
Using the v-GNE $S(x)$ in the objective of~\eqref{eq:refc_filter}
instead of $U_{\rm ref}(x)$, as in~\eqref{eq:filter}, would not affect
feasibility or the convergence of the state to $\xSS$ at the rate
$\rho^{t/2}$, which depend only on the constraint, satisfied by $\USS$.
However, the constraint controls the input only through $B$: since $\xSS=A\xSS+B\vSS$, at $x=\xSS$ it reads
$V(B\Xi u-B\vSS)\le0$, i.e., $B\Xi u=B\vSS$. If $B$ has full column
rank, this pins the input, and $S(x)$ can be used. Indeed, along the closed loop,
$B(v(t)-\vSS)=(x(t+1)-\xSS)-A(x(t)-\xSS)$ is summable, so $v(t)\to\vSS$
summably, and Corollary~\ref{cor:dichotomy} applies. 
In games, however,
several players often act on the same states, and $B$ has a nontrivial
kernel. The component of the input in $\ker B$ is then not constrained
and follows $S(x)$. For instance, for $x^+=ax+v_1+v_2$, only $v_1+v_2$ is
pinned, while the split between the players is inherited from the v-GNE.
Among all plans that keep the state at $\xSS$, the filter
then selects the one closest to the v-GNE $S(\xSS)$, and the inputs
settle, in general, at some $v'\ne\vSS$ with $Bv'=B\vSS$. The state thus
converges to the desired steady state, but the inputs do not. 
Since the
stage costs depend on the inputs directly, $(\xSS,v')$ is in general not
a stationary-game GNE, and the closed-loop regret grows linearly by
Corollary~\ref{cor:dichotomy}. Moreover, the limiting plan differs from
$S(\xSS)$ unless $\xSS$ is a receding-horizon steady state, so the
finite-horizon gap does not vanish either. Such a filter would thus
give up the vanishing gap of \eqref{eq:filter} without gaining bounded
regret. The reference
$U_{\rm ref}(x)$ removes this degree of freedom by steering the entire
plan to $\USS$ near $\xSS$, while far from $\xSS$ it still follows the
players' equilibrium plan $S(x)$.
\hfill$\blacksquare$
\end{remark}

\begin{theorem}
\label{thm:refc}
Let Assumptions~\ref{ass:main} and~\ref{ass:monotone} hold and $\rho\in[\rho_A,1)$. Then:
\begin{enumerate}
\item[$i$)] \emph{Well-posedness:} \eqref{eq:refc_filter} has a unique
solution for every $x$.
\item[$ii$)] \emph{Consistency:} $\widehat S(\xSS)=\USS$.
\item[$iii$)] \emph{Stability:} along the closed loop
$x(t+1)=Ax(t)+B\Xi\widehat S(x(t))$,
\[
\begin{aligned}
    \norm{x(t)-\xSS}&\le\sqrt{\kappa_P}\,\rho^{t/2}\norm{x_0-\xSS}\\
    \norm{\Xi\widehat S(x(t))-\vSS}&\le K_v\rho^{t/2}\norm{x_0-\xSS}
\end{aligned}
\]
with $K_v=D_RL_\alpha\sqrt{\kappa_P/\underline e(R)}$ and
$D_R=\max_{u\in Z}\norm{u-\USS}_R$.
\item[$iv$)] \emph{Bounded regret:} $\sup_T\RCL_{i,T}<\infty$ for all
$i$.
\end{enumerate}
\end{theorem}

The proof is given in Appendix~\ref{app:pf:thm:refc}.

\section{Aligning the Two Steady States}
\label{sec:align}


The reference-consistent filter~\eqref{eq:refc_filter} bounds the
closed-loop regret, but its finite-horizon gap does not vanish in
general: at $\xSS$ it returns $\USS$ (Theorem~\ref{thm:refc}($ii$)), and
every plan $u\in Z$ that keeps the state at $\xSS$, i.e., with
$\Xi u=\vSS$, has a positive gap unless some GNE of the finite-horizon
game at $\xSS$ has first stage $\vSS$. Moreover, the filter is no longer
minimally invasive: near $\xSS$, it modifies $S(x)\neq\USS$ even when
$S(x)$ satisfies the contraction.

By Theorems~\ref{thm:gap} and~\ref{thm:ra}, Lemma~\ref{lem:summable},
and Corollary~\ref{cor:dichotomy}, the filters \eqref{eq:filter} and
\eqref{eq:ra_filter} achieve both a vanishing finite-horizon gap and a
bounded closed-loop regret if and only if the receding-horizon steady
state $(\bar x,\bar v)$ at which they are centered is also a
stationary-game GNE. However, in general, the two notions differ. In this section, we remove
this conflict by modifying the players' horizon costs, instead of the
filter, so that the two steady states coincide.



\subsection{Terminal prices}
\label{sec:endpenalty}

A terminal price that equals the long-run marginal value of the state
corrects the myopia of the finite horizon. Such linear terminal
penalties were introduced in economic MPC as gradient-correcting end
penalties \cite{ZanonFaulwasser2018} and extended to dynamic GNE problems in
\cite{HDF25}, where it is shown that, for every horizon, the constant
steady-state trajectory is a GNE of the penalized open-loop game
\cite[Prop.~10(i)]{HDF25}; the linear end penalty of
\cite[Cor.~11]{HDF25} additionally requires the steady-state multipliers
of the shared constraints to vanish. We use the same terminal price in
linear-quadratic receding-horizon games, where it takes the explicit
form \eqref{eq:costate} below, and prove a stronger property, which the
receding-horizon closed loop requires: if the stationary-game
equilibrium is variational, the constant plan is not merely a GNE of
the penalized game but the v-GNE that the receding-horizon law selects.

Let $(\xSS,\vSS)$ be a
stationary-game GNE. For player $i$, define the \emph{costate}
\begin{equation}
    \pi_i=(I-A^\top)^{-1}\nabla_x\ell_i(\xSS,\vSS)
    \label{eq:costate}
\end{equation}
and add the \emph{terminal price} $\pi_i^\top x(N_p|t)$ to the horizon
cost \eqref{eq:Ji}, while keeping the stage costs $\ell_i$, to get
\begin{equation}
    J_i^\pi(u_i,u_{-i},x)=J_i(u_i,u_{-i},x)+\pi_i^\top x(N_p|t).
    \label{eq:Ji_pi}
\end{equation}
We call the resulting game the \emph{penalized game}, and
denote its v-GNE by $S^\pi(x)$.

Since $D=(I-A)^{-1}B$, the gradient of the stationary cost
\eqref{eq:phi} is
$\nabla_{v_i}\phi_i(v_i;v_{-i})=\nabla_{v_i}\ell_i+B_i^\top(I-A^\top)^{-1}\nabla_x\ell_i$,
evaluated at $(Dv,v)$. Hence $(\xSS,\vSS)$ is a stationary-game
\emph{v-GNE} if and only if there is a common multiplier $\mu\ge0$ with
\begin{equation}
\begin{gathered}
    \nabla_{v_i}\ell_i(\xSS,\vSS)+B_i^\top\pi_i+C_{v,i}^\top\mu=0
    \quad\forall i\\
    \mu^\top(d_v-C_v\vSS)=0 .
\end{gathered}
\label{eq:stationary_vgne}
\end{equation}

\begin{proposition}
\label{prop:endpenalty}
Let Assumptions~\ref{ass:main} and~\ref{ass:monotone} hold for the original game, and let
$(\xSS,\vSS)$ be a stationary-game v-GNE. Then, for every horizon $N_p$:
\begin{enumerate}
\item[$i$)] Assumption~\ref{ass:monotone} holds for the penalized game, with
the same $H$, $G$, $\mu_F$, $m_i$, and $L_S$; only $h$ changes;
\item[$ii$)] $S^\pi(\xSS)=\USS$, where $\USS$ is the constant plan with
stages $\vSS$, and $(\xSS,\USS)$ is a receding-horizon steady state of the
penalized game.
\end{enumerate}
\end{proposition}

The proof is given in Appendix~\ref{app:pf:prop:endpenalty}. The
costate $\pi_i$ is the linear storage function $\psi$ in the proof of
Theorem~\ref{thm:rate} (Appendix~\ref{app:pf:thm:rate}): for
$(x_s,v_s)=(\xSS,\vSS)$ and the stationary best response
$w^\star=v_{{\rm ss},i}$, we have $\psi=\pi_i$. Thus the price that
certifies the regret bound at $(\xSS,\vSS)$ is also the terminal price
that, by ($ii$), makes the receding-horizon law select $(\xSS,\vSS)$.

The fact that the constant plan $S^\pi(\xSS)=\USS$ is a GNE of
the penalized game are the linear-quadratic specialization of
\cite[Prop.~10]{HDF25}; with input-only shared constraints, the costate
condition there reduces to \eqref{eq:costate}. The new element is the
v-GNE property in ($ii$). With player-specific multipliers on the shared
constraints, the constant plan is a GNE of the penalized game, but in
general not its v-GNE $S^\pi(\xSS)$, so the receding-horizon law would
not keep the state at $\xSS$. The common multiplier in
\eqref{eq:stationary_vgne} is exactly what makes $\xSS$ the
receding-horizon steady state, and thus allows us to combine the
terminal prices with the filters.

\begin{theorem}
\label{thm:endpenalty}
Under the assumptions of Proposition~\ref{prop:endpenalty}, apply either
filter \eqref{eq:filter} or \eqref{eq:ra_filter} to the penalized game,
centered at $(\bar x,\bar u)=(\xSS,\USS)$, with $\rho\in[\rho_A,1)$ and
$R\succeq R_H$ for \eqref{eq:ra_filter}. Then, for every $x_0$:
\begin{enumerate}
\item[$i$)] the finite-horizon gap of the penalized game satisfies
$\epsilon(t)=O(\rho^{t/2})$ for \eqref{eq:filter} and
$\epsilon(t)=O(\rho^t)$ for \eqref{eq:ra_filter};
\item[$ii$)] the closed-loop regret computed with the players' original
stage costs $\ell_i$ satisfies $\sup_T\RCL_{i,T}<\infty$ for all $i$.
\end{enumerate}
\end{theorem}
\begin{proof}
By Proposition~\ref{prop:endpenalty}, Assumptions~\ref{ass:main} and~\ref{ass:monotone} hold
for the penalized game, and $(\xSS,\USS)$ is a receding-horizon
steady state of it. \\
$i$) The claim follows from Theorems~\ref{thm:gap} and~\ref{thm:ra},
applied to the penalized game. \\
$ii$) Lemma~\ref{lem:summable} gives summable
convergence to $(\xSS,\vSS)$, and Corollary~\ref{cor:dichotomy} with the
original stage costs $\ell_i$, for which $(\xSS,\vSS)$ is a
stationary-game GNE, gives the claim.
\end{proof}

\subsection{Set-point tracking costs}
\label{sec:prescribed}

Terminal prices steer the closed loop to the stationary-game
equilibrium of the players' own costs. To reach a different, prescribed
steady state instead, the players' stage costs must be replaced by
set-point tracking costs.
Suppose a feasible steady pair $(x_d,v_d)$, $x_d=Ax_d+Bv_d$,
$v_d\in\cV$, is prescribed, e.g., as an equilibrium of an economic
stationary game at a higher hierarchical decision level, whose objectives need not coincide with the players' horizon costs. Let $U_d$ be the constant plan with $U_d(k|t)=v_d$, $k=1,2,\ldots,N_p$, and
design the horizon costs \eqref{eq:Ji} with centered stage costs
\begin{equation}
    \ell_i^{d}(x,v)=
    \begin{bmatrix} v-v_d\\ x-x_d\end{bmatrix}^{\!\top}\!\mathcal W_i
    \begin{bmatrix} v-v_d\\ x-x_d\end{bmatrix},
    \qquad \mathcal W_i\succeq0.
\label{eq:centered}
\end{equation}
These are of the form \eqref{eq:stage_cost} with linear terms
determined by $(x_d,v_d)$. We call the resulting game the
\emph{tracking game} of a designed set-point, and denote its v-GNE by $S^d(x)$.

\begin{proposition}
\label{prop:coincide}
Let Assumptions~\ref{ass:main} and~\ref{ass:monotone} hold for the tracking game. Then, for
every horizon $N_p$:
\begin{enumerate}
\item[$i$)] $S^d(x_d)=U_d$, and $(x_d,U_d)$ is a receding-horizon
steady state of the tracking game;
\item[$ii$)] $(x_d,v_d)$ is a stationary-game GNE for the tracking
costs $\ell_i^d$.
\end{enumerate}
\end{proposition}
\begin{proof}
$i$) From $x_d$, the plan $U_d$ keeps all predicted states at
$x_d$ and has zero cost for every player. All costs are nonnegative, so
$U_d$ is a GNE, and the players' gradients vanish at $U_d$, so it solves
the v-GNE VI. Uniqueness gives $S^d(x_d)=U_d$, and $x_d=Ax_d+B\Xi U_d$.\\
$ii$) The same argument applies to the stationary game with costs $\ell_i^d$.
\end{proof}

If the stage costs can be designed freely, Assumption~\ref{ass:monotone}
can be enforced for the tracking game by the choice of the weights;
Assumption~\ref{ass:main} concerns only $\cV$ and $A$ and is unaffected.
Assumption~\ref{ass:monotone} depends only on the matrix $H$ in
\eqref{eq:affine_F}, which is determined by the weights $\mathcal W_i$
and not by the linear terms, i.e., not by $(x_d,v_d)$.
Adding $\varepsilon\norm{v_i-v_{d,i}}^2$ to $\ell_i^d$ for each player
adds $2\varepsilon I$ to the diagonal blocks of $H$, so
Assumption~\ref{ass:monotone} holds for $\varepsilon$ large enough.
Alternatively, identical weights $\mathcal W_i=\mathcal W\succ0$
make the tracking game a potential game, whose
pseudo-gradient is the gradient of a strongly convex function of the
plan.

\begin{theorem}
\label{thm:both}
Under the assumptions of Proposition~\ref{prop:coincide}, apply either
filter \eqref{eq:filter} or \eqref{eq:ra_filter} to the tracking game,
centered at $(\bar x,\bar u)=(x_d,U_d)$, with $\rho\in[\rho_A,1)$ and
$R\succeq R_H$ for \eqref{eq:ra_filter}. Then, for every $x_0$:
\begin{enumerate}
\item[$i$)] the finite-horizon gap of the tracking game satisfies
$\epsilon(t)=O(\rho^{t/2})$ for \eqref{eq:filter} and
$\epsilon(t)=O(\rho^t)$ for \eqref{eq:ra_filter};
\item[$ii$)] the closed-loop regret computed with any stage costs of the
form \eqref{eq:stage_cost} for which $(x_d,v_d)$ is a stationary-game
GNE satisfies $\sup_T\RCL_{i,T}<\infty$ for all $i$. In particular,
the regret is bounded for the tracking costs $\ell_i^d$ and for any economic stage costs
whose stationary-game GNE is $(x_d,v_d)$.
\end{enumerate}
\end{theorem}
\begin{proof}
By Proposition~\ref{prop:coincide}, $(x_d,U_d)$ is a receding-horizon
steady state of the tracking game. $i$) The claim follows from
Theorems~\ref{thm:gap} and~\ref{thm:ra}, applied to the tracking game.
$ii$) By
Lemma~\ref{lem:summable}, both closed loops converge summably to
$(x_d,v_d)$, and Corollary~\ref{cor:dichotomy}, applied with any stage
costs for which $(x_d,v_d)$ is a stationary-game GNE, gives the claim.
\end{proof}

Theorem~\ref{thm:both} requires authority over the players' horizon
costs, as in tracking MPC. The centered costs are then a design choice,
and the economic objectives enter only through the choice of
$(x_d,v_d)$. This is the game-theoretic counterpart of economic MPC with
a target steady state \cite{AngeliAmritRawlings2012,DiehlAmritRawlings2011}.

\begin{remark}
\label{rem:modified_costs}
In Theorems~\ref{thm:endpenalty} and~\ref{thm:both}, the vanishing gap
refers to the modified horizon costs, which are imposed, like the
filter, by a coordinator. With terminal prices, however, the regret is
bounded for the players' own stage costs $\ell_i$, so that no player
gains in the long run from abandoning the receding-horizon law.
\end{remark}

\section{Numerical Examples}
\label{sec:example}

We compare the stability filters described in the previous sections on a simple two-state, two-agent example, and on a more complex example related to controlling four drones carrying a payload.
The proposed filters \eqref{eq:filter}, \eqref{eq:ra_filter}, \eqref{eq:refc_filter} require solving a second-order cone program at every step,
which we solve online with the interior-point solver
Clarabel~\cite{GC26}, interfaced through CVXPY~\cite{DB16cvxpy}.

Moreover, the filters require the v-GNE
$S(x)$ and, in the case of \eqref{eq:ra_filter}, its multipliers
$\lambda(x)$ at every step. We compute these quantities offline using the approach of
~\cite{BT26qp}, where a v-GNE of a monotone linear-quadratic GNE problem and its
multipliers are obtained together from the single convex QP
\begin{equation}
\begin{aligned}
    \min_{u,\lambda}\ &u^\top H_su+(Gx+h)^\top u+d^\top\lambda
    +\tfrac{\zeta}2\norm{(u,\lambda)}^2\\
    \text{s.t.}\ &Hu+Gx+h+C^\top\lambda=0\\
    &Cu\le d,\quad\lambda\ge0
\end{aligned}
\label{eq:mpqp}
\end{equation}
with $H_s=\frac12(H+H^\top)$. For $\zeta=0$, the objective equals
the complementarity gap $\lambda^\top(d-Cu)$ on the feasible set, so its
minimizers with zero value are exactly the v-GNEs with their
multipliers; for $\zeta>0$, \eqref{eq:mpqp} is strongly convex
\cite{BT26qp}.

For small-sized game-theoretic MPC problems, as the state $x$ enters \eqref{eq:mpqp}
only through the linear term of the objective and the right-hand side of
the equality constraints, we treat~\eqref{eq:mpqp} as a strongly-convex multiparametric QP
and compute offline the mapping $x\mapsto(u_{\rm r}(x),\lambda_{\rm r}(x))$,
which is continuous and piecewise affine on a polyhedral partition of the
state space~\cite{BMDP02}. Then, online computation reduces to a simple 
point location problem within the polyhedral partition to compute the GNE
at each step.

The certificate of
Lemma~\ref{lem:certificate} remains valid with $(S(x),\lambda(x))$
replaced by any pair feasible for \eqref{eq:mpqp}, because its proof
uses only stationarity and feasibility; complementarity is needed only
for $\Psi_x(S(x))=0$, which becomes the complementarity gap
$\lambda_{\rm r}^\top(d-Cu_{\rm r})$ of the pair. Hence
Theorem~\ref{thm:ra}($i$) and ($iii$), as well as the bound
$\epsilon(\widetilde S^{\rm ra}(x),x)\le\Psi_x(\bar u)$ used in the proof
of ($iv$), hold verbatim with the regularized data, and Theorem~\ref{thm:ra}($ii$) holds
up to this gap, which vanishes as
$\zeta\to0$ \cite{BT26qp}. The regularization $\zeta$ is therefore
chosen small enough that this gap is negligible compared with the
finite-horizon gaps of interest, e.g., $\zeta=10^{-7}$ in
Section~\ref{sec:toy}.

Computing the receding-horizon steady state requires solving the affine VI of
Proposition~\ref{prop:fixed_point}. Although Assumption~\ref{ass:monotone}
does not imply that $H+GM$ is monotone, when it is, as in
Section~\ref{sec:drones}, the VI is again a monotone LQ game and is solved as
in~\cite{BT26qp}. Otherwise, one can iterate $u\leftarrow S(Mu)$ as
in~\cite{TB26arxiv}, which converges if $L_S\norm{M}<1$, or, for small
problems, enumerate the active sets of the VI, as in Section~\ref{sec:toy}.
The stationary-game GNE of Section~\ref{sec:stationary_reference} is a VI
on $\cV$, whose dimension is that of a single stage. Both are computed
offline once.

All tests are run in Python on an Apple M5 Max. The Python code to reproduce the results reported below is available at \texttt{\small \url{https://github.com/bemporad/Stability_Filters_RHG}}.

\subsection{Vanishing finite-horizon
equilibrium gap: Simple two-player example}
\label{sec:toy}
Consider the following system
\begin{equation}
    x(t+1)=0.9\,x(t)+\begin{bmatrix}0.25&1\\1&0.5\end{bmatrix}v(t)
\label{eq:simple-system}
\end{equation}
where $v(t)$ is subject to the bounds $|v_1|\leq1$, $|v_2|\leq0.3$,
with each $v_i$ controlled by player $i$. By using~\eqref{eq:simple-system} also as a prediction model, we design a RHG
with stage costs $\ell_i(x,v)=(x_i-x^{\rm r}_i)^2+v_i^2$, $i=1,2$, and horizon $N_p=3$,
so $n_u=6$. Each player cares about its own state, but due to the $B$ matrix in~\eqref{eq:simple-system} its input acts more strongly on the state of the other player. We consider two
settings, which differ only in the targets: (a) $x^{\rm r}=(0,2)$ and
(b) $x^{\rm r}=(0,0)$. The matrix $A$ is Schur, and in both settings the
game is strongly monotone, $\mu_F=0.898$, but not a potential game, as 
$\norm{H-H^\top}/\norm{H}=0.27$.

\begin{figure*}[t]
\centering
\includegraphics[width=0.78\textwidth]{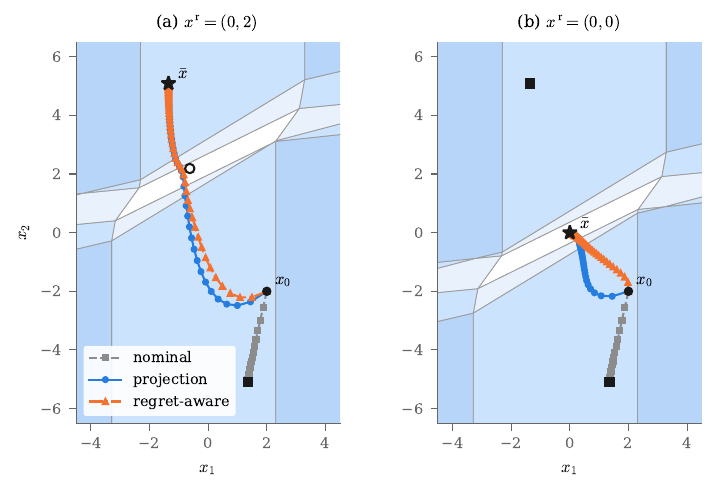}
\caption{Two-player example, settings (a) and (b): closed-loop
trajectories from $x_0$ under the nominal RHG (gray), the projection
filter~\eqref{eq:filter} (blue), and the regret-aware
filter~\eqref{eq:ra_filter} (orange), and polyhedral partition of the explicit v-GNE.
Star: receding-horizon steady state $\bar x$ chosen for the
filters; circle: unstable receding-horizon steady state; squares:
saturated receding-horizon steady states.}
\label{fig:toy_partition}
\end{figure*}

Both settings have three receding-horizon steady states. At
$x_s=(-0.63,2.19)$ in (a) and at $x_s=(0,0)$ in (b), no constraint is active, so the
local gain \eqref{eq:K} is $K=-H^{-1}G$, and $A+B\Xi K$ has eigenvalues
$1.563$ and $0.5$: the players destabilize each other, and
\eqref{eq:local_contraction} fails for every $P$. At $\pm(1.35,-5.09)$,
in both settings, the input of player~$2$ is saturated at the first two
stages of the plan, and $A+B\Xi K$ has eigenvalues $0.9$ and $0.81$.
From $x_0=(2,-2)$, the nominal closed loop settles at the undesirable  state
$(1.35,-5.09)$ in
both settings (Fig.~\ref{fig:toy_partition}). 

We compute the v-GNE and its multipliers as the explicit solution of \eqref{eq:mpqp}
with $\zeta=10^{-7}$, where $(u,\lambda)\in\R^{18}$ and the parameter $x\in[-10,10]^2$,
in $0.27$~s using PDAQP \cite{pdaqp}. In both
settings, the solution has $27$ critical regions, 
and $18$ in (a) and $17$ in (b) distinct affine laws for
the applied input $v=\Xi S(x)$. 
Since $x^{\rm r}$ enters $\ell_i$
only through the term $-2x^{\rm r}_ix_i$, $h$ is linear in $x^{\rm r}$, which
thus enters \eqref{eq:mpqp} linearly, as $x$ does. Hence, $x^{\rm r}$ can
also be treated as a parameter: with $(x,x^{\rm r})\in[-10,10]^4$, a single
explicit solution, valid for all targets, has $31$ critical regions and is
computed in $0.33$~s.

\begin{figure*}[t]
\centering
\includegraphics[width=\textwidth]{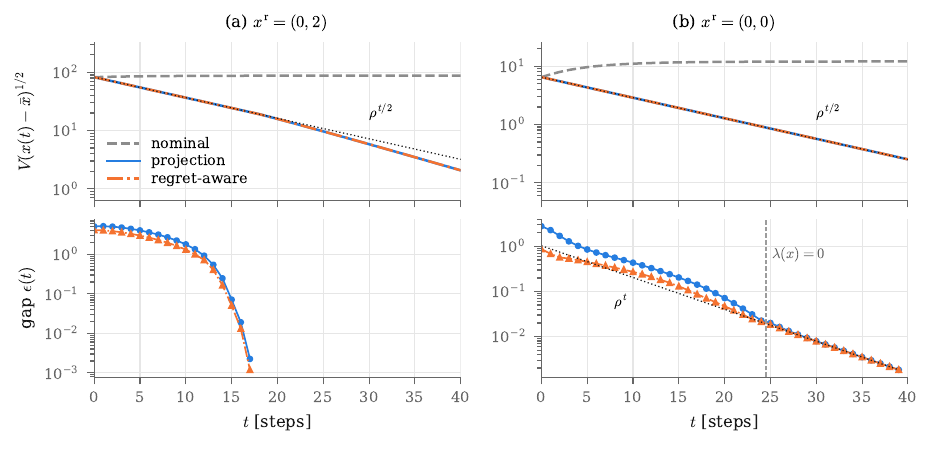}
\caption{Two-player example, settings (a) and (b): distance from $\bar x$
(top) and finite-horizon gap (bottom) under the nominal RHG (gray), the
projection filter~\eqref{eq:filter} (blue), and the regret-aware
filter~\eqref{eq:ra_filter} (orange). The gap of the nominal loop is
zero. In (a), the gap of both filtered loops is zero for $t\geq18$. In
(b), the dashed line marks the last step with $\lambda(x)\neq0$. 
}
\label{fig:toy_time}
\end{figure*}

We compare the nominal RHG with the projection filter~\eqref{eq:filter}
and the regret-aware filter~\eqref{eq:ra_filter}, for which we set
$\rho=0.85$ and $R=R_H$ in both settings.
In (a), the filters must be centered at a receding-horizon steady
state, which the target $x^{\rm r}=(0,2)$ is not. The closest one,
$(-0.63,2.19)$, is unstable for the nominal RHG, and centering the
filters there leads to persistent intervention, as shown below for
setting (b), where the filters are centered at the analogous steady
state $\bar x=(0,0)$ (Fig.~\ref{fig:toy_time}(b)).
We therefore center the filters at the saturated steady state
$\bar x=(-1.35,5.09)$: player~$1$ pays the same stage cost, $2.26$, as at
$(1.35,-5.09)$, where the nominal loop settles, whereas player~$2$, whose
target is $x^{\rm r}_2=2$, pays $9.65$ instead of $50.4$. We take $P$
solving $A_K^\top PA_K-\gamma^2P=-\gamma^2I$, where $A_K=A+B\Xi K$ and
$\gamma^2=0.995\rho$. Then $A^\top PA=0.81P$, the multipliers of the two
active bounds at $\bar u$ are $5.0$ and $2.2$, and
\eqref{eq:local_contraction} holds with $\rho$ replaced by $0.842$, so
Theorem~\ref{thm:finite_time} applies. 

Both filtered loops converge to
$\bar x$ and intervene only at the first $18$ steps
(Fig.~\ref{fig:toy_time}(a)); afterwards, the nominal RHG converges to
$\bar x$ by itself. The filters are thus needed only to select the
receding-horizon steady state, not to stabilize it. For $t\leq14$, a
bound of player~$2$ is active along the plan, $\lambda(x)\neq0$, and the
gap of the regret-aware filter is $19$--$33\%$ smaller than that of the
projection filter. Since $\bar x$ is not a stationary-game GNE, the
closed-loop regret of player~$1$ grows linearly along both filtered
loops, with slope $\delta_1^\star=1.01$, whereas $\delta_2^\star=0$
(Corollary~\ref{cor:first_coordinate}).

In (b), we center the filters at $\bar x=0$ and take $P=I/0.19$, which
solves $A^\top PA-P=-I$. Since \eqref{eq:local_contraction} fails, the
filters intervene at every step, with the decrease constraint active, so
$V(x(t)-\bar x)=\rho^tV(x_0-\bar x)$ (Fig.~\ref{fig:toy_time}(b)). For
$t\leq24$, the upper bound of player~$2$ is active along the plan, and
the gap of the regret-aware filter is up to $3.4$ times smaller than
that of the projection filter, consistent with the first-order term in
\eqref{eq:gap_bound}. Afterwards, $\lambda(x)=0$, the two filters
coincide, and the gap decays as $\rho^t$, the second-order term. In
(b), $\bar x=0$ is also a stationary-game GNE, since both players reach
zero stage cost there, so the closed-loop regret is bounded as well:
this is a case in which the two steady states coincide.

Set-point tracking costs (Section~\ref{sec:prescribed}) can make
the targets of (a) themselves the receding-horizon steady state. With
$\ell_i^d(x,v)=(x_i-x^{\rm r}_i)^2+(v_i-v_{d,i})^2$ and
$v_d=(0.229,-0.057)$, for which $x^{\rm r}=Ax^{\rm r}+Bv_d$, the pair
$(x^{\rm r},U_d)$ is a receding-horizon steady state of the tracking game
(Proposition~\ref{prop:coincide}). As in (b), it is unstable for the
nominal RHG, since $A+B\Xi K$ has eigenvalues $1.563$ and $0.5$. The
projection filter applied to the tracking game, centered at
$(x^{\rm r},U_d)$ with $P$ and $\rho$ as in (b), intervenes at every
step and drives the state from $x_0$ to $x^{\rm r}$. Its gap vanishes,
below $10^{-3}$ for $t\geq50$, and the regrets with respect to
$\ell_i^d$ stay bounded, at $(7.43,51.48)$ for all $T\geq100$, as
guaranteed by Theorem~\ref{thm:both}.

\subsection{Bounded closed-loop regret: Four drones carrying a suspended load}
\label{sec:drones}
\subsubsection{Model}
\begin{figure}[t]
\centering
\includegraphics[width=\columnwidth]{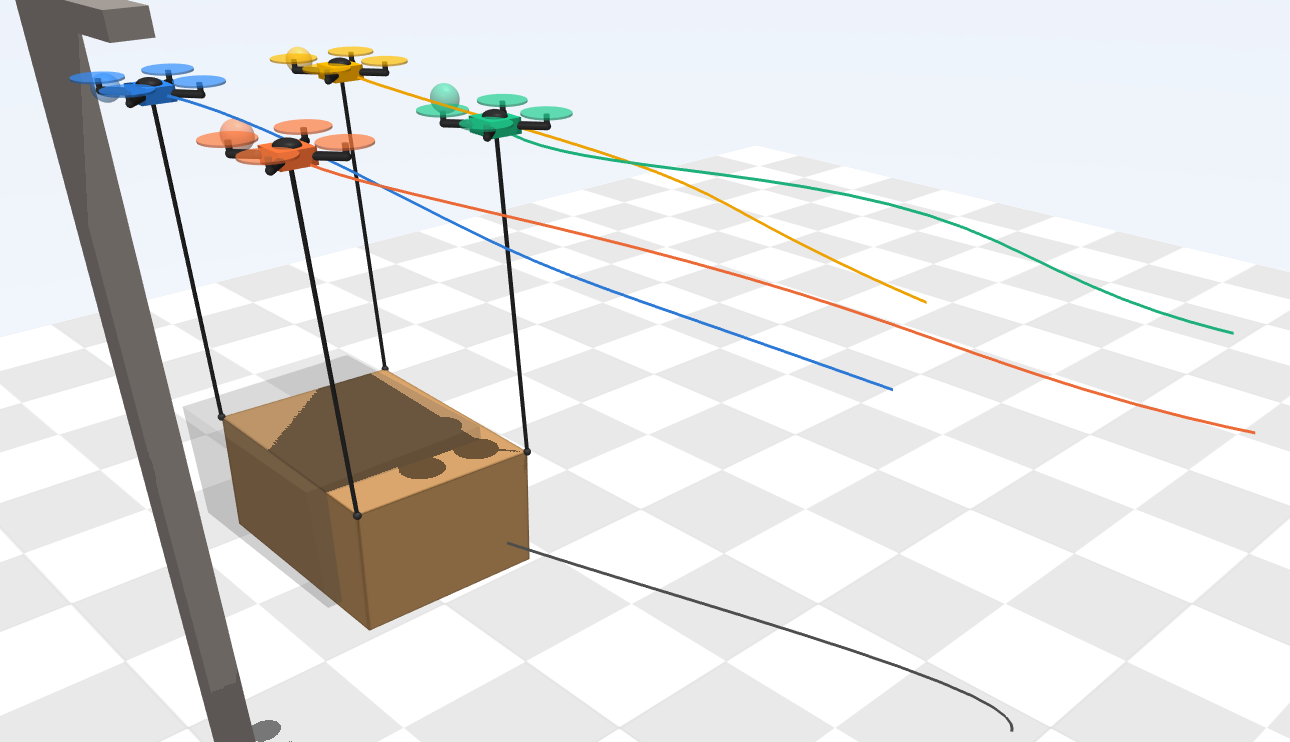}
\caption{Drone example rendered in MuJoCo: closed loop with
the projection filter at $t=2.5$~s, with the paths of the drones
(colored) and of the box (gray) since $t=0$. The spheres mark the
hover positions of the drones, the translucent box that of the box.
The gray pillar and beam represent the obstacle that restricts
drone~$1$ (blue). The state is replayed from the linearized model; the drones are tilted
along their thrust vectors.}
\label{fig:drone_mujoco}
\end{figure}

We consider four quadrotors of mass $m_d=1$~kg carrying a box of mass
$m_b=1.2$~kg and size $0.8\times0.6\times0.4$~m, attached by wires of length
$1$~m to the corners of its upper face (Fig.~\ref{fig:drone_mujoco}). 

Each drone is considered as a point mass with
linear drag, whose attitude loop tracks a commanded thrust vector instantaneously, the
box is a rigid body, and the wires are rigid links of negligible mass.
Let $d_i,b\in\R^3$ be the positions of drone $i$ and of the box relative
to hover, $\theta\in\R^3$ the roll-pitch-yaw angles of the box,
$R(\theta)$ its rotation matrix, and $\omega\in\R^3$ its angular velocity
in the body frame. The dynamics are
\begin{equation}
\begin{aligned}
    m_d\ddot d_i&=f_i-m_dge_3-\beta_d\dot d_i-\tau_in_i,\quad i=1,\dots,4\\
    m_b\ddot b&=-m_bge_3-\beta_b\dot b+\textstyle\sum_{i=1}^4\tau_in_i\\
    J\dot\omega&=-\omega\times J\omega-\beta_r\omega
    +\textstyle\sum_{i=1}^4\tau_i\,c_i\times R(\theta)^\top n_i\\
    \dot\theta&=E(\theta)\omega
\end{aligned}
\label{eq:drone_model}
\end{equation}
where $f_i$ is the thrust vector of drone $i$,
$g=9.81$~m/s$^2$, $\beta_d=0.2$~Ns/m, $\beta_b=0.1$~Ns/m, $\beta_r=0.02$~Nms, $J$ is
the inertia matrix of the box, $E(\theta)$ maps $\omega$ to the rates of
the roll-pitch-yaw angles, and $c_i$ is the $i$th corner of the upper face of the
box in its body frame. The tension $\tau_i\geq0$ acts along the unit vector
$n_i$ from $b+R(\theta)c_i$ to drone $i$ and keeps the wire length
$\norm{c_i+e_3+d_i-b-R(\theta)c_i}$ equal to $1$~m, where $c_i+e_3$ is the
hover position of drone $i$. 

We discretize the dynamics with sampling time $0.1$~s and linearize them
at hover. The discretization is a semi-implicit Euler step,
in which the wire tensions are not states but are computed at each step
so that the wire lengths are kept exactly, as Lagrange multipliers of the
rigid links. The linear model
is the Jacobian of this step at hover,
computed by central finite differences, with the thrust vectors $f_i$
as inputs. The state of the linear model is
$\tilde x=(d_1,\dot d_1,\dots,d_4,\dot d_4,b,\theta,\dot b,\omega)\in\R^{36}$.

Each drone runs its own position loop,
\begin{equation*}
    f_i=f_0e_3+k_p(v_i-d_i)-k_d\dot d_i
\end{equation*}
where $f_0=(m_d+m_b/4)g=12.75$~N is the hover thrust, and $k_p=2.61$~N/m, $k_d=3.14$~Ns/m the LQR gains
designed on the point-mass model of the drone alone, with weights $I$
and $0.1I$. The input $v_i\in\R^3$ of player $i$ is thus the offset of
the position setpoint of drone $i$ from its hover position, and $v=(v_1,\dots,v_4)\in\R^{12}$.

Since the wire lengths are kept exactly, the $8$ directions of $\tilde x$
that violate them to first order are not reachable and vanish in
two steps. We therefore work on the reachable subspace, with the
coordinates $x\in\R^{28}$ of $\tilde x=Wx$, where the columns of $W$ form an
orthonormal basis of it. The resulting model has the
form~\eqref{eq:system}, with $n_x=28$ and input $v$, and the
local loops make $A$ Schur, $\operatorname{spr}(A)=0.973$, and satisfy the conditions of
Assumption~\ref{ass:main}.

\subsubsection{Game} 
Player $i$ wants its drone in its slot above the box, the
box at its own target $r_i$, the box level, and small setpoint offsets.
This is captured by the stage cost
\begin{multline*}
    \ell_i(x,v)=5\norm{d_i-b}^2+\norm{b-r_i}^2+w_i\norm{\theta}^2\\
    +0.1\bigl(\norm{\dot d_i}^2+\norm{\dot b}^2\bigr)
    +0.35\norm{v_i}^2+10^{-4}\norm{x}^2
\end{multline*}
with $x$ and $v$ as defined above, 
and $(w_1,\dots,w_4)=(0.01,0.1,1,10)$, $r_1=r_2=(1.5,0,0.5)$~m, and
$r_3=r_4=(-0.5,0,0)$~m. The targets enter $\ell_i$ through the linear
terms $-2r_i^\top b$, so $h\ne0$. Since $d_i$, $b$, $\theta$, $\dot d_i$, $\dot b$
are components of $\tilde x=Wx$, $\ell_i$ is a quadratic function of $x$
and $v$ of the form \eqref{eq:stage_cost}, up to the constant
$\norm{r_i}^2$. 

The setpoints are confined to a
workspace, $|v_{ij}|\leq0.4$~m, $j=1,2,3$, except for drone~$1$, which is
restricted to $|v_{1j}|\leq0.04$~m, e.g., by an obstacle. Neighboring
drones $(i,j)\in\{(1,2),(2,3),(3,4),(4,1)\}$ keep their horizontal
setpoint distances within $0.25$~m of the nominal ones,
$|v_{ia}-v_{ja}|\leq0.25$~m, $a=1,2$. These shared constraints keep the
formation: the drones stay within communication range, do not collide,
and the wires stay close to vertical, where the linear model is valid.

With $N_p=5$, $n_u=60$, the
game is strongly monotone with $\mu_F=0.669$, and it is not a potential
game, $\norm{H-H^\top}/\norm{H}=0.064$. Since $H+GM$ is positive
definite, the receding-horizon steady state $(\bar x,\bar u)$ is unique by
Proposition~\ref{prop:fixed_point}. At $\bar u$, the vertical
setpoint of drone~$1$ is at its bound, with multiplier
$1.5\cdot10^{-2}$. At the stationary-game GNE $(\xSS,\vSS)$, which lies at
$\norm{\bar x-\xSS}=0.18$, two bounds of drone~$1$ and the formation
constraint between drones~$2$ and~$3$ are active. The stationary
deviation gains \eqref{eq:sdg} at $(\bar x,\bar v)$ are
$\delta^\star=(0.011,0.100,0.013,0.010)$.

\subsubsection{Filters} 
We take $P$ from
$(A/\gamma)^\top P(A/\gamma)-P=-I$ with
$\gamma=1.002\operatorname{spr}(A)$, which gives $\rho_A=0.951$, close
to its infimum $\operatorname{spr}(A)^2=0.947$, and set $\rho=\rho_A$,
$R=R_H$ in \eqref{eq:filter} and \eqref{eq:ra_filter}, and
$\alpha(x)=\min\{1,\norm{x-\xSS}/0.5\}$ in \eqref{eq:refc_filter}. The
nominal RHG converges, $\operatorname{spr}(A+B\Xi K)=0.977$, but not at
the rate prescribed by $P$ and $\rho$: \eqref{eq:local_contraction}
fails, since $\bar e(P^{-1/2}(A+B\Xi K)^\top P(A+B\Xi K)P^{-1/2})=2.71$,
so the filters may intervene arbitrarily close to $\bar x$.

\subsubsection{Results} 
The box starts at rest at $(-2,-1,-0.5)$~m with yaw
$0.5$~rad and vertical wires. At each step, $(S(x),\lambda(x))$ is
computed exactly in $0.04$~ms on average by the parametric active-set solver gPAQ \cite{BT26gpaq} via the NashOpt interface \cite{NashOpt}. Fig.~\ref{fig:drone_conv} shows the
closed loops over $40$~s. Along all loops, formation
constraints are active during most of the first $1.4$~s. 

All filtered loops converge at the prescribed
rate, the projection and regret-aware filters to $\bar x$, the
reference-consistent filter to $\xSS$. The projection and the
regret-aware filter intervene after $t=4.2$~s. At most time steps, their gaps coincide and are of
second order in $\norm{x-\bar x}$. At some steps, however, the projection filter releases
the active bound of drone~$1$, and its gap jumps to about $10^{-6}$:
this is the first-order term $\lambda(x)^\top(d-Cu)$ in
\eqref{eq:gap_bound}. The regret-aware filter prices this term, and its
gap shows no such jumps (Theorem~\ref{thm:ra}). The
reference-consistent filter intervenes at every step after
$t=3.1$~s, and its gap converges to
$\epsilon(\USS,\xSS)=0.19$: it is not minimally invasive.

Fig.~\ref{fig:drone_regret} shows the closed-loop regrets, together
with those of the constant open-loop input $v(t)\equiv\vSS$ of
Remark~\ref{rem:constant_input}. Along the
nominal, projection, and regret-aware loops, $\RCL_{i,T}$ grows linearly
with slope $\delta_i^\star$, as predicted by Theorem~\ref{thm:rate} and
Corollary~\ref{cor:first_coordinate}; e.g., the slope of player~$2$
between $T=300$ and $T=400$ is $0.0999$. Along the
reference-consistent loop, the regrets are bounded
(Theorem~\ref{thm:refc}).

\subsubsection{Terminal prices} 
The stationary-game GNE $(\xSS,\vSS)$
is variational: \eqref{eq:stationary_vgne} holds with the common
multiplier $\mu=(0.72,0.35,0.16)$ of the three active constraints. We
therefore add the terminal prices \eqref{eq:costate} to the horizon
costs, which changes only $h$ (Proposition~\ref{prop:endpenalty}($i$)).

\begin{figure}[t]
\centering
\includegraphics[width=\columnwidth]{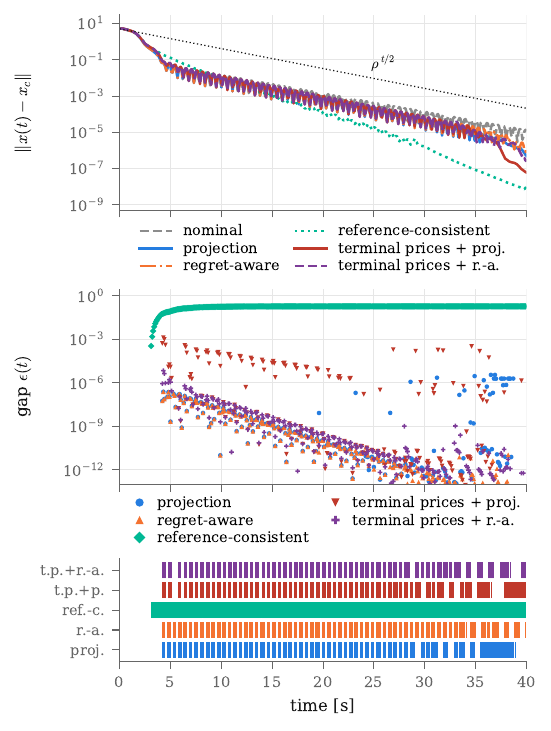}
\caption{Drone example under the nominal RHG (gray), the projection
filter~\eqref{eq:filter} (blue), the regret-aware
filter~\eqref{eq:ra_filter} (orange), the reference-consistent
filter~\eqref{eq:refc_filter} (green), and the projection (red) and
regret-aware (purple) filters applied to the penalized
game~\eqref{eq:Ji_pi} with terminal prices. Top: distance from the steady state
($x_c=\bar x$ for the nominal, projection, and regret-aware loops,
$x_c=\xSS$ for the others).
Middle: finite-horizon gap $\epsilon(t)$ at the steps
where it is nonzero (it is zero along the nominal loop);
for the loops with terminal prices, the gap of the penalized game. Bottom: steps
at which the filters modify $S(x)$.}
\label{fig:drone_conv}
\end{figure}

In agreement with Proposition~\ref{prop:endpenalty}($ii$),
$\norm{S^\pi(\xSS)-\USS}=3\cdot10^{-15}$, whereas
$\norm{S(\xSS)-\USS}=0.75$ without the prices. We apply both filters to
the penalized game, centered at $(\xSS,\USS)$, with the same $P$,
$\rho$, and $R$ as above. Both loops converge to $\xSS$
(Fig.~\ref{fig:drone_conv}). The gap of the penalized game vanishes,
below $1.1\cdot10^{-9}$ after $t=20$~s for the regret-aware filter. For
the projection filter, it is of first order in $\norm{x-\xSS}$, up
to $3\cdot10^{-4}$ after $t=20$~s, since three constraints are active at
$\USS$ with positive multipliers, and the filter releases them at some
steps. 

\begin{figure}[t]
\centering
\includegraphics[width=\columnwidth]{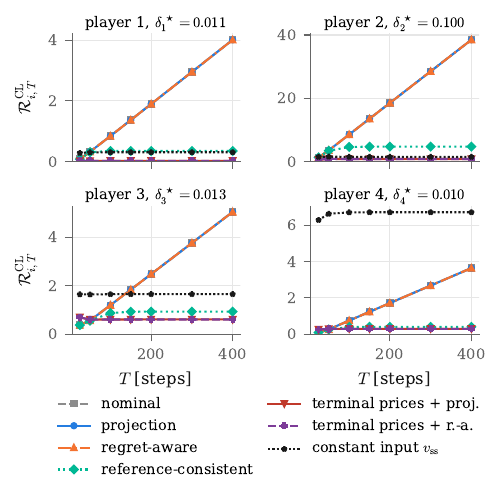}
\caption{Drone example: closed-loop regret
$\RCL_{i,T}$ of each player under the nominal RHG (gray), the projection
filter~\eqref{eq:filter} (blue), the regret-aware
filter~\eqref{eq:ra_filter} (orange), the reference-consistent
filter~\eqref{eq:refc_filter} (green), and the projection (red) and
regret-aware (purple) filters applied to the penalized
game~\eqref{eq:Ji_pi} with terminal prices, and the constant open-loop
input $v(t)\equiv\vSS$ (black, dotted). The nominal, projection, and regret-aware
curves overlap and grow with slope $\delta_i^\star$; the
reference-consistent curves are bounded, and the curves with
terminal prices are bounded and lowest.}
\label{fig:drone_regret}
\end{figure}

Condition \eqref{eq:local_contraction} fails also at
$(\xSS,\USS)$, so both filters keep intervening until the end of the
simulation. The regrets, computed with the original stage costs
$\ell_i$, are bounded (Theorem~\ref{thm:endpenalty}): at $T=400$, they
are $(0.02,0.81,0.60,0.29)$ for both filters, against
$(4.0,38.5,5.1,3.6)$ for the projection filter centered at $\bar x$ and
$(0.35,4.7,0.93,0.40)$ for the reference-consistent filter
(Fig.~\ref{fig:drone_regret}). Thus, among the filtered loops, only those with terminal prices
achieve both a vanishing gap and bounded regret.
The constant open-loop input $v(t)\equiv\vSS$ of
Remark~\ref{rem:constant_input} also converges to $\xSS$ and has bounded
regrets, but larger ones, $(0.31,1.46,1.65,6.72)$ at $T=400$: the
filters with terminal prices achieve lower regret for every player, and
the reference-consistent filter for players~$3$ and~$4$. Thus the
transient, which bounded regret alone does not capture, is improved by
the receding-horizon law (see Remark~\ref{rem:constant_input}).

The input matrix $B$ has rank $11$: alternating vertical setpoint offsets, up for drones
$2$ and $4$ and down for drones $1$ and $3$, produce no net force or
torque on the box and are absorbed by the wires. If the filter is
centered at $\xSS$ but tracks $S(x)$ instead of $U_{\rm ref}(x)$, the
state converges to $\xSS$ and $\norm{B(v(t)-\vSS)}\to0$, but the inputs
settle at $\norm{v(t)-\vSS}=0.06$~m, along $\ker B$, and the regret of
player~$1$ grows at about $0.011$ per step (see Remark~\ref{rem:why_ref}).

\section{Conclusion}
\label{sec:conclusion}
In this paper, we have shown how stability filters can render 
receding-horizon games stable while the finite-horizon equilibrium gap vanishes, 
and, under a local contraction condition, they stop intervening in finite time. 
Whether the players are also satisfied with the realized closed loop depends on the steady state
it converges to: closed-loop regret is bounded if and only if this is a
stationary-game equilibrium, which in general differs from the
receding-horizon steady state. Filters can target either notion,
with complementary guarantees, and terminal prices, which keep the
players' stage costs, or set-point tracking costs make the two
coincide, so that both guarantees hold. Open problems include handling state constraints, a turnpike
result for receding-horizon games, and target-free filters.

\appendices
\section{Proofs}
\label{app:proofs}

\subsection{Proof of Proposition~\ref{prop:fixed_point}}
\label{app:pf:prop:fixed_point}

\begin{proof}
Since $A$ is Schur, $I-A$ is invertible, and
$\bar x=A\bar x+B\Xi\bar u$ is equivalent to $\bar x=M\bar u$. By
definition of $S$, $\bar u=S(\bar x)$ holds if and only if $\bar u\in Z$
and $\langle H\bar u+G\bar x+h,\ z-\bar u\rangle\ge0$ for all $z\in Z$.
Substituting $\bar x=M\bar u$, the pair $(\bar x,\bar u)$ satisfies
\eqref{eq:fixed_point} if and only if $\bar x=M\bar u$ and
\[
    \bar u\in Z,\qquad
    \langle(H+GM)\bar u+h,\ z-\bar u\rangle\ge0\quad\forall z\in Z
\]
i.e., $\bar u$ solves $\operatorname{VI}(Z,(H+GM)u+h)$.
The map $u\mapsto(H+GM)u+h$ is affine, hence
continuous, and $Z$ is nonempty, compact, and convex. Therefore, the variational inequality has a
solution \cite[Cor.~2.2.5]{FaccPang1}, and, thus, a
receding-horizon steady state exists. Note that neither monotonicity of
$H+GM$ nor uniqueness of $S(x)$ is needed for this step.

\emph{Uniqueness.} Under Assumption~\ref{ass:monotone}, $S$ is single-valued
and $L_S$-Lipschitz. Let $\bar u_1,\bar u_2$ be two solutions. By the
characterization, $\bar u_k=S(M\bar u_k)$, $k=1,2$, so
$\norm{\bar u_1-\bar u_2}\le L_S\norm{M}\norm{\bar u_1-\bar u_2}$. If
$L_S\norm{M}<1$, then $\bar u_1=\bar u_2$, and hence
$\bar x_1=M\bar u_1=\bar x_2$. If instead $H+GM$ is strongly monotone, let
$\bar u_1,\bar u_2$ solve $\operatorname{VI}(Z,(H+GM)u+h)$. Taking
$z=\bar u_2$ in the inequality for $\bar u_1$, $z=\bar u_1$ in the one for
$\bar u_2$, and adding gives
$(\bar u_1-\bar u_2)^\top(H+GM)(\bar u_1-\bar u_2)\le0$, hence
$\bar u_1=\bar u_2$ and $\bar x_1=\bar x_2$.
\end{proof}

\subsection{Proof of Lemma~\ref{lem:certificate}}
\label{app:pf:lem:certificate}

\begin{proof}
By strong monotonicity, $H$ is nonsingular, and $D_H\succ0$ since
$H_{ii}\succeq m_iI$; hence $R_H\succ0$. Fix a player $i$, a unilateral
deviation $z=(z_i,u_{-i})\in Z$, and let $w_i=u_i-z_i$,
$\delta=u-S(x)$, and $\lambda=\lambda(x)$. Since $J_i$ is quadratic in
$u_i$ with Hessian $H_{ii}$, the second-order expansion is exact,
$J_i(u,x)-J_i(z_i,u_{-i},x)=F_i(u,x)^\top w_i-\frac12w_i^\top H_{ii}w_i$.
Since $F$ is affine, $F(u,x)=F(S(x),x)+H\delta$, and the KKT conditions
give $F_i(S(x),x)=-C_i^\top\lambda$, where $C_i$ collects the columns of
$C$ acting on $u_i$. As $z$ differs from $u$ only in block $i$,
$C_iw_i=Cu-Cz$, and $\lambda\ge0$, $Cz\le d$ yield
$F_i(u,x)^\top w_i=\lambda^\top(Cz-Cu)+(H\delta)_i^\top w_i
\le\lambda^\top(d-Cu)+(H\delta)_i^\top w_i$. Maximizing the resulting
concave quadratic over all $w_i$, attained at
$w_i=H_{ii}^{-1}(H\delta)_i$, bounds the gain of player $i$ by
$\lambda^\top(d-Cu)+\frac12\norm{(H\delta)_i}^2_{H_{ii}^{-1}}$ for every
deviation. Taking the maximum over $i$ and bounding it by the sum,
$\max_i\frac12\norm{(H\delta)_i}^2_{H_{ii}^{-1}}\le\frac12(H\delta)^\top D_H^{-1}H\delta=\frac12\delta^\top R_H\delta\le\frac12\norm{\delta}_R^2 = \frac12\|u-S(x)\|_R^2$.
Finally, $\epsilon(u,x)\ge0$ since $z_i=u_i$ is admissible, and
$\Psi_x(S(x))=0$ since $\delta=0$ and $\lambda^\top(d-CS(x))=0$ by
complementarity.
\end{proof}

\subsection{Proof of Theorem~\ref{thm:ra}}
\label{app:pf:thm:ra}

\begin{proof}
$i$) The plan $\bar u$ is feasible for \eqref{eq:ra_filter} at
every $x$, as in Theorem~\ref{thm:gap}($i$).
The feasible set is nonempty and compact, and $\Psi_x$ is continuous and
strongly convex, since $R\succeq R_H\succ0$. Hence the minimizer exists
and is unique.

$ii$) If \eqref{eq:nominal_contraction} holds, then $S(x)$ is
feasible for \eqref{eq:ra_filter}. By Lemma~\ref{lem:certificate},
$\Psi_x(S(x))=0\le\Psi_x(u)$ for all $u\in Z$, so $S(x)$ is optimal, and
by uniqueness $\widetilde S^{\rm ra}(x)=S(x)$. Since $S(x)$ is a GNE,
$\epsilon(S(x),x)=0$.

$iii$) The proof of Theorem~\ref{thm:gap}($iii$) uses
only the contraction constraint, which is the same in
\eqref{eq:filter} and \eqref{eq:ra_filter}; see \cite{TB26arxiv}.

$iv$) Let $\mathcal A$ be the active set of $C\bar u\le d$, with
rows $c_k^\top$, and let
\begin{align*}
    r_1&=\min_{k\notin\mathcal A}\frac{d_k-c_k^\top\bar u}{\norm{c_k}L_S}\in(0,\infty]\\
    T_1(x_0)&=\min\bigl\{t:\ \sqrt{\kappa_P}\rho^{t/2}\norm{x_0-\bar x}<r_1\bigr\}.
\end{align*}
We first show a local bound. Let $\norm{x-\bar x}<r_1$. For
every row $k\notin\mathcal A$, the Lipschitz continuity \eqref{eq:S_lip}
of $S$ gives
$c_k^\top S(x)\le c_k^\top\bar u+\norm{c_k}L_S\norm{x-\bar x}<d_k$, so
the row is inactive at $S(x)$, and complementarity gives
$\lambda_k(x)=0$. For every row $k\in\mathcal A$, $d_k-c_k^\top\bar u=0$.
Hence $\lambda(x)^\top(d-C\bar u)=0$, and, since $\bar u=S(\bar x)$,
\[
    \Psi_x(\bar u)=\tfrac12\norm{\bar u-S(x)}_R^2
    \le\tfrac12\bar e(R)L_S^2\norm{x-\bar x}^2 .
\]
The plan $\bar u$ is feasible for \eqref{eq:ra_filter}: $\bar u\in Z$,
and, by \eqref{eq:fixed_point}, $Ax+B\Xi\bar u-\bar x=A(x-\bar x)$, so
$V(Ax+B\Xi\bar u-\bar x)\le\rho_AV(x-\bar x)\le\rho V(x-\bar x)$. Since
$\widetilde S^{\rm ra}(x)$ minimizes $\Psi_x$ over the feasible set of
\eqref{eq:ra_filter}, $\Psi_x(\widetilde S^{\rm ra}(x))\le\Psi_x(\bar u)$,
and Lemma~\ref{lem:certificate} gives
\[
    \epsilon(\widetilde S^{\rm ra}(x),x)\le\Psi_x(\widetilde S^{\rm ra}(x))
    \le\Psi_x(\bar u)\le\tfrac12\bar e(R)L_S^2\norm{x-\bar x}^2 .
\]
Along the closed loop, ($iii$) gives
$\norm{x(t)-\bar x}\le\sqrt{\kappa_P}\rho^{t/2}\norm{x_0-\bar x}$, which
is smaller than $r_1$ for $t\ge T_1(x_0)$. Inserting this bound into the
local bound gives
$\epsilon(t)\le\frac12\bar e(R)L_S^2\kappa_P\rho^t\norm{x_0-\bar x}^2$
for $t\ge T_1(x_0)$. For $t<T_1(x_0)$, the
trajectory remains in the compact sublevel set
$\{x:\ V(x-\bar x)\le V(x_0-\bar x)\}$, on which the multipliers admit
a bounded selection and $\epsilon(t)\le\Psi_x(\bar u)$ is bounded. Since
$T_1(x_0)$ is finite, $\epsilon(t)\le C(x_0)\rho^t$ for all $t\ge0$ with
a finite constant $C(x_0)$.
\end{proof}

\subsection{Proof of Lemma~\ref{lem:summable}}
\label{app:pf:lem:summable}

\begin{proof}
By Theorems~\ref{thm:gap}($iii$) and~\ref{thm:ra}($iii$), both closed loops satisfy
$\norm{x(t)-\bar x}\le\sqrt{\kappa_P}\rho^{t/2}\norm{x_0-\bar x}$, so the
state terms are summable. For the inputs, let $\xi=x-\bar x$ and recall
that $\bar u$ is feasible for both filters at every $x$ (see the proof of
Theorem~\ref{thm:ra}($iv$)). By $S(\bar x)=\bar u$ and \eqref{eq:S_lip},
$\norm{S(x)-\bar u}\le L_S\norm{\xi}$. Since $\norm{\Xi}\le1$, it
suffices to bound the distance of the filtered plan to $\bar u$.

\emph{Projection filter.} Since $\widetilde S(x)$ is the feasible plan
closest to $S(x)$ in $\norm{\cdot}_R$, we get
$\norm{\widetilde S(x)-S(x)}_R\le\norm{\bar u-S(x)}_R$, hence
$\norm{\widetilde S(x)-S(x)}\le\sqrt{\bar e(R)/\underline e(R)}\,L_S\norm{\xi}=:C_\delta\norm{\xi}$
and $\norm{\widetilde S(x)-\bar u}\le(C_\delta+L_S)\norm{\xi}$.

\emph{Regret-aware filter.} $\Psi_x$ is a quadratic with Hessian $R$,
and $\widetilde S^{\rm ra}(x)$ minimizes it over the convex feasible set
of \eqref{eq:ra_filter}, which contains $\bar u$. By the first-order
optimality condition and $\Psi_x\ge0$ (Lemma~\ref{lem:certificate}),
\begin{align*}
    \tfrac12\norm{\bar u-\widetilde S^{\rm ra}(x)}_R^2
    &\le\Psi_x(\bar u)-\Psi_x(\widetilde S^{\rm ra}(x))\\
    &\le\tfrac12\norm{\bar u-S(x)}_R^2+\lambda(x)^\top(d-C\bar u).
\end{align*}
By complementarity, $\lambda(x)^\top d=\lambda(x)^\top CS(x)$, so
$\lambda(x)^\top(d-C\bar u)=\lambda(x)^\top C(S(x)-\bar u)\le\norm{C^\top\lambda(x)}L_S\norm{\xi}$.
Along the closed loop, $x(t)$ remains in the compact set
$\{x:\ V(x-\bar x)\le V(x_0-\bar x)\}$, on which
$\norm{\xi}\le\sqrt{\kappa_P}\norm{x_0-\bar x}$ and the selection
$\lambda$ is bounded, say $\norm{C^\top\lambda(x)}\le\Lambda(x_0)$.
Hence $\norm{\widetilde S^{\rm ra}(x(t))-\bar u}\le C_v(x_0)\norm{\xi(t)}^{1/2}$
with the finite constant
$C_v(x_0)^2=\bigl(\bar e(R)L_S^2\sqrt{\kappa_P}\norm{x_0-\bar x}+2\Lambda(x_0)L_S\bigr)/\underline e(R)$.

Finally, since $\norm{\xi(t)}$ decays as $\rho^{t/2}$, the input terms
$\norm{v(t)-\bar v}$ decay as $\rho^{t/2}$ for \eqref{eq:filter} and at
least as $\rho^{t/4}$ for \eqref{eq:ra_filter}, and are summable.
\end{proof}

\subsection{Proof of Theorem~\ref{thm:finite_time}}
\label{app:pf:thm:finite_time}

\begin{proof}
\emph{Local affine form.} Strong monotonicity, applied to $\bar u+\Theta z$
and $\bar u$, gives $z^\top\Theta^\top H\Theta z\ge\mu_F\norm{z}^2$, so
$\Theta^\top H\Theta$ is invertible. For $u(\xi)=\bar u+K\xi$, the active constraints stay
active, and
$\Theta^\top(Hu(\xi)+G(\bar x+\xi)+h)=\Theta^\top F(\bar u,\bar x)=0$, since
$F(\bar u,\bar x)\in\operatorname{range}C_{\mathcal A}^\top$. Linear
independence yields multipliers that are affine in $\xi$. Strict
complementarity keeps them positive, and the inactive constraints remain
strict, for $\norm{\xi}\le r_0$ with some $r_0>0$. Hence $u(\xi)$
satisfies the KKT conditions of the v-GNE at $\bar x+\xi$, and
$S(\bar x+\xi)=\bar u+K\xi$ by uniqueness.

\emph{Local nonintervention.} Let $\eta=\underline e(P)r_0^2$ and
$x\in\Omega_\eta$, so that $\norm{\xi}\le r_0$. By
\eqref{eq:fixed_point},
$Ax+B\Xi S(x)-\bar x=A\xi+B\Xi(S(x)-\bar u)=(A+B\Xi K)\xi$, and
\eqref{eq:local_contraction} gives $V((A+B\Xi K)\xi)\le\rho V(\xi)$,
i.e., $S(x)$ satisfies \eqref{eq:nominal_contraction}.
Theorem~\ref{thm:gap}($ii$) for the projection filter, and
Theorem~\ref{thm:ra}($ii$) for the regret-aware filter, give
$S^{\rm f}(x)=S(x)$, and $\epsilon(S(x),x)=0$ since $S(x)$ is a GNE.

\emph{Invariance and finite time.} The filter constraint gives
$V(x^+-\bar x)\le\rho V(x-\bar x)$, so $\Omega_\eta$ is forward
invariant and $V(x(t)-\bar x)\le\rho^tV(x_0-\bar x)$. If
$V(x_0-\bar x)\le\eta$, then $x(t)\in\Omega_\eta$ for all $t\ge0$.
Otherwise, $\rho^tV(x_0-\bar x)\le\eta$ for $t\ge T(x_0)$, since
$\log\rho<0$.
\end{proof}

\subsection{Proof of Theorem~\ref{thm:rate}}
\label{app:pf:thm:rate}

\begin{proof}
Fix a player $i$ and $T\ge1$. Write $\ell_s=\ell_i(x_s,v_s)$,
$p_s=\phi^\star_i(b_{i,s})$, so that $\delta_i^\star=\ell_s-p_s$, and
$\delta(t)=v_{-i}(t)-v_{s,-i}$. Let $\sigma_x=\sum_{t\ge0}\norm{x(t)-x_s}$
and $\sigma_v=\sum_{t\ge0}\norm{v(t)-v_s}\ge\sum_{t\ge0}\norm{\delta(t)}$.
For an admissible deviation $w_i\in\mathcal D_{i,T}$, let $z$ be the
state it generates, $z(t+1)=Az(t)+B_iw_i(t)+B_{-i}v_{-i}(t)$,
$z(0)=x_0$, and let
$J^{\rm dev}_{i,T}(w_i)=\sum_{t<T}\ell_i(z(t),(w_i(t),v_{-i}(t)))$, so
that $\RCL_{i,T}=J^{\rm CL}_{i,T}-\inf_{w_i}J^{\rm dev}_{i,T}(w_i)$ by
\eqref{eq:RCL}. We show that there are constants $K,K',K''\ge0$,
independent of $T$ and $w_i$, such that
\begin{align}
    \bigl|J^{\rm CL}_{i,T}-T\ell_s\bigr|&\le K
    \label{eq:JCL_ss}\\
    J^{\rm dev}_{i,T}(w_i)&\ge Tp_s-K'\quad\text{for all } w_i\in\mathcal D_{i,T}
    \label{eq:pf_lower}\\
    \inf_{w_i\in\mathcal D_{i,T}}J^{\rm dev}_{i,T}(w_i)&\le Tp_s+K''.
    \label{eq:pf_achieve}
\end{align}
Then $T\delta_i^\star-K-K''\le\RCL_{i,T}\le T\delta_i^\star+K+K'$.

 Since $A$ is Schur, there are $c\ge1$ and
$\alpha\in(0,1)$ with $\norm{A^t}\le c\alpha^t$. Hence, if
$e(t+1)=Ae(t)+f(t)$, then
\begin{equation}
    \textstyle\sum_{t<T}\norm{e(t)}\le\frac{c}{1-\alpha}\bigl(\norm{e(0)}
    +\sum_{t<T}\norm{f(t)}\bigr).
    \label{eq:pf_sum}
\end{equation}
Let $v_{\max}=\max_{v\in\cV}\norm{v}$ and
$R_x=c\norm{x_0}+c\norm{B}v_{\max}/(1-\alpha)$. Every trajectory that
starts at $x_0$ and is driven by inputs in $\cV$, and every steady state
$Dv$ with $v\in\cV$, has norm at most $R_x$. On the compact convex set
$\mathcal B=\{(x,v):\norm{x}\le R_x,\ \norm{v}\le2v_{\max}\}$, let
$L_\ell=\max_{\mathcal B}\norm{\nabla\ell_i}$, so that
\begin{equation}
    \bigl|\ell_i(x,v)-\ell_i(x',v')\bigr|\le
    L_\ell\bigl(\norm{x-x'}+\norm{v-v'}\bigr)
    \label{eq:pf_lip}
\end{equation}
for all $(x,v),(x',v')\in\mathcal B$. All pairs used below lie in
$\mathcal B$, since their inputs are in $\cV$ or have the form
$(w_i,v_{s,-i})$ with $w_i$ and $v_{s,-i}$ subvectors of elements of
$\cV$.

\emph{1)} By \eqref{eq:pf_lip},
$|\ell_i(x(t),v(t))-\ell_s|\le L_\ell(\norm{x(t)-x_s}+\norm{v(t)-v_s})$.
Summing over $t<T$ gives \eqref{eq:JCL_ss} with
$K=L_\ell(\sigma_x+\sigma_v)$.

\emph{2)} Let $w^\star$ be a minimizer of
\eqref{eq:pvalue} at $b_{i,s}$. It exists because the feasible set is
nonempty (it contains $v_{s,i}$) and compact, as a section
$\{w:(w,v_{s,-i})\in\cV\}$ of the compact set $\cV$
(Assumption~\ref{ass:main}). Let $\lambda_i\ge0$ be a
KKT multiplier, which exists because the constraints are linear. Let
$\omega^\star=D(w^\star,v_{s,-i})$ and
$\psi=(I-A^\top)^{-1}\nabla_x\ell_i(\omega^\star,(w^\star,v_{s,-i}))$.
Consider
\begin{align*}
    \Lambda(x,w)={}&\ell_i\bigl(x,(w,v_{s,-i})\bigr)-p_s
    +\lambda_i^\top\bigl(C_{v,i}w-b_{i,s}\bigr)\\
    &+\psi^\top\bigl(Ax+B_iw+B_{-i}v_{s,-i}-x\bigr).
\end{align*}
The function $\Lambda$ is convex, since $\ell_i$ is convex in $(x,v_i)$.
At $(\omega^\star,w^\star)$, its value is zero by complementarity, and
$\nabla_x\Lambda=\nabla_x\ell_i-(I-A^\top)\psi=0$. Moreover,
$\nabla_w\Lambda=\nabla_{v_i}\ell_i+B_i^\top\psi+C_{v,i}^\top\lambda_i
=\nabla\phi_i(w^\star;v_{s,-i})+C_{v,i}^\top\lambda_i=0$, where the
middle equality follows from \eqref{eq:phi} and $D=(I-A)^{-1}B$, and the
last from stationarity. Hence $\Lambda\ge0$.
Now evaluate $\Lambda$ along an admissible deviation. By the dynamics,
$Az(t)+B_iw_i(t)+B_{-i}v_{s,-i}-z(t)=z(t+1)-z(t)-B_{-i}\delta(t)$. By
admissibility,
$C_{v,i}w_i(t)\le d_v-C_{v,-i}v_{-i}(t)=b_{i,s}-C_{v,-i}\delta(t)$, so
$\lambda_i^\top(C_{v,i}w_i(t)-b_{i,s})\le\norm{\lambda_i}\norm{C_{v,-i}}\norm{\delta(t)}$.
Together with \eqref{eq:pf_lip} applied in $v_{-i}$, the inequality
$\Lambda(z(t),w_i(t))\ge0$ gives
\begin{align*}
    \ell_i\bigl(z(t),(w_i(t),v_{-i}(t))\bigr)\ge{}&p_s
    -\psi^\top\bigl(z(t+1)-z(t)\bigr)\\
    &-c_\Lambda\norm{\delta(t)}
\end{align*}
with
$c_\Lambda=L_\ell+\norm{\psi}\norm{B_{-i}}+\norm{\lambda_i}\norm{C_{v,-i}}$.
Summing over $t<T$, the middle term telescopes, and
$\norm{z(t)}\le R_x$. This gives \eqref{eq:pf_lower} with
$K'=2\norm{\psi}R_x+c_\Lambda\sigma_v$.

\emph{3)} For $t<T$, let
$W(t)=\{w:\ (w,v_{-i}(t))\in\cV\}=\{w:\ C_{v,i}w\le b_{i,s}-C_{v,-i}\delta(t)\}$.
This set is nonempty, since it contains $v_i(t)$. Let
$w_i(t)=\operatorname{proj}_{W(t)}(w^\star)$, which is admissible. Since
$C_{v,i}w^\star\le b_{i,s}$, Hoffman's error bound \cite{hoffman} gives
$\norm{w_i(t)-w^\star}\le\kappa_i\norm{C_{v,-i}}\norm{\delta(t)}$, with
$\kappa_i$ depending only on $C_{v,i}$. The error
$e(t)=z(t)-\omega^\star$ satisfies
$e(t+1)=Ae(t)+B_i(w_i(t)-w^\star)+B_{-i}\delta(t)$, so
$\sum_{t<T}\norm{e(t)}$ is bounded independently of $T$ by
\eqref{eq:pf_sum}. Since
$\ell_i(\omega^\star,(w^\star,v_{s,-i}))=\phi_i(w^\star;v_{s,-i})=p_s$,
\eqref{eq:pf_lip} gives
\begin{align*}
  \ell_i\bigl(z(t),(w_i(t),v_{-i}(t))\bigr)\le{}&p_s
  +L_\ell\bigl(\norm{e(t)}+\norm{\delta(t)}\\
  &+\norm{w_i(t)-w^\star}\bigr).
\end{align*}
Summing over $t<T$ gives \eqref{eq:pf_achieve}.
\end{proof}

\subsection{Proof of Theorem~\ref{thm:refc}}
\label{app:pf:thm:refc}

\begin{proof}
$i$) $\USS$ is feasible since $Ax+B\Xi \USS-\xSS=A(x-\xSS)$ and
$V(A\xi)\le\rho_AV(\xi)\le\rho V(\xi)$. Thus, the feasible set is nonempty,
compact, and convex, and the objective is strongly convex since
$R\succ0$, so the minimizer exists and is unique.

$ii$) At $x=\xSS$, $\alpha(\xSS)=0$ gives $U_{\rm ref}(\xSS)=\USS$,
which is feasible by ($i$), so it is the unique optimizer.

$iii$) The constraint gives
$V(x(t)-\xSS)\le\rho^tV(x_0-\xSS)$, hence the state bound. The filter
\eqref{eq:refc_filter} is the $R$-projection of $U_{\rm ref}(x)$ onto a
closed convex set that contains $\USS$, and projections onto closed
convex sets are nonexpansive with respect to points of the set, i.e.,
$\norm{\widehat S(x)-\USS}_R\le\norm{U_{\rm ref}(x)-\USS}_R$. Since
$U_{\rm ref}(x)-\USS=\alpha(x)(S(x)-\USS)$, $S(x)\in Z$, and
\eqref{eq:alpha_growth} holds, this gives
$\norm{\widehat S(x)-\USS}_R\le D_RL_\alpha\norm{x-\xSS}$. Since $\Xi$
extracts the first stage, $\norm{\Xi(\widehat S(x)-\USS)}\le
\norm{\widehat S(x)-\USS}\le\norm{\widehat S(x)-\USS}_R/\sqrt{\underline e(R)}$,
and $\Xi\USS=\vSS$. Combining with the state bound gives the input bound.

$iv$) By ($iii$), the closed loop converges summably to the
stationary-game GNE $(\xSS,\vSS)$, and Corollary~\ref{cor:dichotomy}
gives the claim.
\end{proof}

\subsection{Proof of Proposition~\ref{prop:endpenalty}}
\label{app:pf:prop:endpenalty}

\begin{proof}
$i$) The predicted terminal state is affine in the plan,
$x(N_p|t)=A^{N_p}x+\Gamma u$ for some matrix $\Gamma$. Hence
$\pi_i^\top x(N_p|t)$ adds the constant vector $\Gamma_i^\top\pi_i$
to the gradient of $J_i$ with respect to $u_i$, and leaves all second
derivatives unchanged.

$ii$) Fix player $i$ and write $x_k=x(k|t)$ and $u_k=u(k|t)$.
Since $x_{k+1}-x_k=Ax_k+Bu_k-x_k$, telescoping gives
\[
    \pi_i^\top x_{N_p}
    =\pi_i^\top x_0+\sum_{k=0}^{N_p-1}\pi_i^\top(Ax_k+Bu_k-x_k).
\]
Hence the penalized horizon cost equals
$\sum_{k=0}^{N_p-1}\tilde\ell_i(x_k,u_k)+\pi_i^\top x_0$, with the
\emph{rotated stage cost}
$\tilde\ell_i(x,v)=\ell_i(x,v)+\pi_i^\top(Ax+Bv-x)$, and the last term
does not depend on the plan.

At $(\xSS,\vSS)$, the definition \eqref{eq:costate} gives
$\nabla_x\tilde\ell_i=\nabla_x\ell_i-(I-A^\top)\pi_i=0$, and
\eqref{eq:stationary_vgne} gives
$\nabla_{v_i}\tilde\ell_i=\nabla_{v_i}\ell_i+B_i^\top\pi_i=-C_{v,i}^\top\mu$.

Now consider the constant plan $\USS$ from $x_0=\xSS$. It keeps the
predicted state at $x_k=\xSS$ for all $k$, since $\xSS=A\xSS+B\vSS$. The
derivative of the penalized cost with respect to $u_i(k|t)$ is
$\nabla_{v_i}\tilde\ell_i(x_k,u_k)$ plus terms of the form
$(A^jB_i)^\top\nabla_x\tilde\ell_i(x_{k'},u_{k'})$, $k'>k$, which arise
from the effect of $u_i(k|t)$ on later states. The latter vanish, since
$\nabla_x\tilde\ell_i=0$ at $(\xSS,\vSS)$. Hence every stage of the
pseudo-gradient at $\USS$ equals $-C_{v,i}^\top\mu$, i.e.,
\[
    F^\pi(\USS,\xSS)+C^\top(\mathbf 1_{N_p}\otimes\mu)=0
\]
where $F^\pi$ is the pseudo-gradient of the penalized game. The
multiplier $\mathbf 1_{N_p}\otimes\mu\ge0$ is complementary to
$d-C\USS=\mathbf 1_{N_p}\otimes(d_v-C_v\vSS)$, and $\USS\in Z$. These are the
KKT conditions of $\operatorname{VI}(Z,F^\pi(\cdot,\xSS))$, which are
sufficient on the polyhedron $Z$. By (i) and uniqueness of the v-GNE,
$S^\pi(\xSS)=\USS$. Finally, $\xSS=A\xSS+B\Xi \USS$.
\end{proof}

\section{Relation to the certificate of \texorpdfstring{\cite{hall2026stability}}{Hall et al.}}
\label{app:hall}

We show that the LMI certificate of \cite[Thm.~1]{hall2026stability}
implies the local contraction condition \eqref{eq:local_contraction},
but not conversely: the certificate must hold for all input increments
compatible with the global cocoercivity of the solution map, i.e., for
the worst unconstrained game compatible with this bound, whereas
\eqref{eq:local_contraction} involves only the actual local gain at
$\bar u$, which reflects the active constraints.

\emph{The certificate.} Restricted to polyhedral constraints and
quadratic costs, the setting of \cite{hall2026stability} is a special
case of ours: $A$ is Schur, the stage costs are
$\ell_i(x,v)=x^\top W_ix+w_i^\top x+\ell_{u,i}(v)$ with $W_i\succ0$,
no state--input cross terms, and $\ell_{u,i}$ strongly convex in $v_i$,
the horizon is $N_p>1$, and the game is strongly monotone. Then the
pseudo-gradient is $F(u,x)=Hu+h+Gx$, and the solution
map $\varphi=(Hu+h+N_Z)^{-1}$, with $S(x)=\varphi(-Gx)$, is
$\mu_F$-cocoercive. Theorem~1 of \cite{hall2026stability} certifies
global asymptotic stability of an equilibrium of $f(x)=Ax+B\Xi S(x)$ if
there are $P\succ0$, $\tau>0$, and $\varepsilon>0$ with
\[
    \begin{bmatrix}A^\top PA-P&A^\top PB\Xi\\ *&(B\Xi)^\top PB\Xi\end{bmatrix}
    +\tau\begin{bmatrix}0&-\frac12G^\top\\ *&-\mu_FI\end{bmatrix}
    \preceq-\varepsilon I,
\]
i.e., for all $(\Delta x,\Delta u)$,
\[
    V(A\Delta x+B\Xi\Delta u)-V(\Delta x)+\tau q
    \le-\varepsilon\norm{(\Delta x,\Delta u)}^2
\]
with $q=-\Delta x^\top G^\top\Delta u-\mu_F\norm{\Delta u}^2$, which is
nonnegative whenever $\Delta x=x-y$ and $\Delta u=S(x)-S(y)$, by the
cocoercivity of $\varphi$.

\emph{The certificate implies our condition.} With $\Delta x=x-y$ and
$\Delta u=S(x)-S(y)$, $q\ge0$, hence
$V(f(x)-f(y))\le V(x-y)-\varepsilon\norm{x-y}^2$ for all $x,y$. Taking
$\Delta u=0$ shows $A^\top PA\prec P$, so $P$ is an admissible filter
matrix with $\rho_A<1$. Taking $y=\bar x$, and
$\rho\ge\max\{\rho_A,1-\varepsilon/\bar e(P)\}$,
\eqref{eq:nominal_contraction} holds at every $x$, so the filters never
intervene. In particular, in the setting of
Theorem~\ref{thm:finite_time}, $V((A+B\Xi K)\xi)\le\rho V(\xi)$ for all
small $\xi$, which is \eqref{eq:local_contraction}.

\emph{The converse fails.} The pair $\Delta u=-G\Delta x/\mu_F$ gives
$q=0$, so the LMI enforces
$(A-B\Xi G/\mu_F)^\top P(A-B\Xi G/\mu_F)\prec P$, and thus
$\operatorname{spr}(A-B\Xi G/\mu_F)<1$, independently of the
constraints. Consider, for instance, one player with $x^+=0.5x+v$,
$|v|\le1$, $N_p=2$, and $\ell(x,v)=10(x-3)^2+v^2$, which is in the
class of \cite{hall2026stability}. With $u=(u_0,u_1)$, $x(1|t)=0.5x+u_0$,
so $H=\operatorname{diag}(22,2)$, $G=(10,0)$, $h=(-60,0)$, and
$\mu_F=2$. Then $S(x)=(\min\{1,\max\{-1,(60-10x)/22\}\},0)$, the
receding-horizon steady state is $\bar x=2$, $\bar u=(1,0)$, with
multiplier $18>0$ on the active bound, and $S\equiv\bar u$ near $\bar x$,
so $K=0$ and \eqref{eq:local_contraction} holds for every admissible $P$
(Section~\ref{sec:finite_time}). However,
$A-B\Xi G/\mu_F=0.5-5=-4.5$, so the LMI is infeasible for every $P$.
The nominal loop converges to $\bar x$ from every initial state
(verified numerically on a grid of $[-100,100]$). The certificate also
gives no conclusion when the nominal RHG is unstable, whereas the
filters still render the closed loop globally exponentially stable
(Theorems~\ref{thm:gap} and~\ref{thm:ra}). Finally, the equilibrium
certified in \cite{hall2026stability} is not characterized there, except
with an additional terminal constraint \cite[Prop.~3]{hall2026stability},
whereas ours is the receding-horizon steady state of
Definition~\ref{def:rh_ss}.

\bibliographystyle{IEEEtran}
\bibliography{tac_main_bib}

\end{document}